\documentclass[10pt,letterpaper]{article}
\usepackage[textwidth=5.8in,textheight=9in,centering]{geometry}
\usepackage{times}
\usepackage{amsmath,amssymb,amsthm}
\usepackage{graphicx,booktabs}
\usepackage{algorithm,algorithmic}
\usepackage[authoryear,round]{natbib}
\usepackage[hidelinks,pdfusetitle]{hyperref}

\newtheorem{theorem}{Theorem}
\newtheorem{proposition}[theorem]{Proposition}
\newtheorem{lemma}[theorem]{Lemma}
\newtheorem{corollary}[theorem]{Corollary}
\newtheorem{assumption}[theorem]{Assumption}
\newtheorem{remark}[theorem]{Remark}
\newcommand{\bs}{\ensuremath\boldsymbol}
\renewcommand{\eqref}[1]{equation~\ref{#1}}

\title{Communication-Efficient Robust Reduced-Rank Regression for Distributed Data}
\author{Zhaojun Hu\thanks{Equal contribution.},\quad
Yifan Gu\footnotemark[1],\quad
Jirong Deng\thanks{Corresponding author.}\\[0.5em]
\normalsize Center for Applied Statistics and School of Statistics, Renmin University of China}
\date{\vspace{-1em}}
\hypersetup{pdfauthor={Zhaojun Hu, Yifan Gu, Jirong Deng}}

\begin{document}
\maketitle

\begin{abstract}
Large-scale multivariate data are often distributed across multiple machines and contaminated by outliers, which complicates efficient and interpretable modeling of shared low-rank structure. To address both challenges, we propose a \textbf{D}istributed \textbf{R}obust \textbf{R}educed-\textbf{R}ank \textbf{R}egression (D4R) framework based on a refined surrogate loss. D4R separates local outlier correction from global low-rank estimation while reducing both computation and communication costs. Theoretically, we establish non-asymptotic error bounds showing that D4R reaches the target statistical rate after finite communication rounds. Simulations and real-data studies demonstrate the robustness and efficiency of our method.
\end{abstract}

\section{Introduction}

Multivariate response data are ubiquitous in modern statistical applications, ranging from gene expression analysis in genomics \citep{zhi2013network} to asset allocation in finance \citep{senneret2016covariance}. In the big data era, such datasets are often partitioned across multiple local agents or devices due to constraints such as data privacy, transmission bandwidth, or storage limitations \citep{kairouz2021advances}, and frequently contain observations  contaminated by measurement errors, outliers, or adversarial corruption. Examples include anomalous measurements in wireless sensor networks \citep{lopezvalcarce2016distributed}, data contamination in distributed multi-sensor systems \citep{jiang2024novel}, and local anomalies in decentralized multivariate time-series data \citep{le2025federated}. A classical and widely studied approach to model such contamination is the mean-shift formulation in robust multivariate regression \citep{she2017robust}. Specifically, we consider the following model
\begin{equation}\label{eq:model_sample}
    \boldsymbol{y}_i =  \boldsymbol{B}^{*\top} \boldsymbol{x}_i + \sqrt{N}\boldsymbol{c}_i^* + \boldsymbol{\epsilon}_i,\ i=1,\ldots,N
\end{equation}
where $\boldsymbol{B}^* \in \mathbb{R}^{p\times q}$ is the true coefficient matrix, $\boldsymbol{c}_i^* \in \mathbb{R}^q$ captures possible adversarial contamination, and $\boldsymbol{\epsilon}_i \in \mathbb{R}^q$ is the random noise vector.

Let $\bs Y = [\bs y_1, \ldots, \bs y_N]^\top \in \mathbb{R}^{N \times q}$ and $\bs X = [\bs x_1, \ldots, \bs x_N]^\top \in \mathbb{R}^{N \times p}$. Define the contamination matrix $\boldsymbol{C}^*=[\boldsymbol{c}_1^*,\ldots,\boldsymbol{c}_N^*]^\top\in\mathbb{R}^{N\times q}$ and the noise matrix $\boldsymbol{\mathcal{E}}=[\boldsymbol{\epsilon}_1,\ldots,\boldsymbol{\epsilon}_N]^\top\in\mathbb{R}^{N\times q}$. Model \ref{eq:model_sample} can then be equivalently written in matrix form as
\begin{equation}\label{eq:contamination_model}
    \boldsymbol{Y} = \boldsymbol{X} \boldsymbol{B}^* + \sqrt{N}\boldsymbol{C}^* + \boldsymbol{\mathcal{E}}
    = [\boldsymbol{X} \ \sqrt{N}\boldsymbol{I}]
    \begin{pmatrix}
        \boldsymbol{B}^* \\
        \boldsymbol{C}^*
    \end{pmatrix}
    + \boldsymbol{\mathcal{E}},
\end{equation}
where the scaling factor $\sqrt{N}$ normalizes the augmented design so that the columns of $[\bs X \ \sqrt{N} \bs I]$ have comparable scales.
Due to the overparameterization of the above formulation, meaningful estimation requires structural assumptions. We assume that the coefficient matrix $\boldsymbol{B}^*$ is low-rank, reflecting that the $q$ responses are driven by a small number of shared latent factors. The low-rank paradigm has found widespread application across many fields, including compressed sensing \citep{fan2019generalized}, image recovery \citep{lu2019tensor}, and sensor localization \citep{nguyen2019localization}. In addition, we assume that $\bs C^*$ is row-sparse because contamination usually affects only a small fraction of observations \citep{liu2003robust,huber2011robust}. Similar row-sparse structures appear in robust principal component analysis \citep{hubert2019mac} and low-rank approximation with outlying observations \citep{bhaskara2018low}.

Although the contamination model \ref{eq:contamination_model} has been widely used in robust multivariate regression, existing theoretical analyses have mainly focused on the joint estimation or prediction error of $(\bs B^*,\bs C^*)$; see, for example, \citet{she2017robust}. This is primarily because the regression signal $\boldsymbol{X}\boldsymbol{B}^*$ and the contamination component $\boldsymbol{C}^*$ are coupled, creating a nontrivial identification issue that makes analyzing them individually  challenging. In many applications, however, the principal inferential target is the low-rank coefficient matrix $\bs B^*$, whereas $\bs C^*$ serves as a nuisance component that captures sample-wise outlying effects. Therefore, establishing estimation guarantees for $\bs B^*$ itself is both statistically more informative and practically more relevant. To the best of our knowledge, such guarantees for $\bs B^*$ under adversarial contamination remain largely unexplored.

Beyond the identification issue arising from the coupling between $\bs B^*$ and $\bs C^*$, the distributed setting introduces additional statistical and computational challenges. A naive solution is a one-shot divide-and-conquer strategy \citep{lee2017communication}, which fits the model \ref{eq:contamination_model} separately on each machine and averages the resulting estimators. However, this strategy can be suboptimal: limited local samples and contamination may bias the local estimates, while averaging neither removes this bias nor preserves low-rank structure \citep{chen2022robust}. Another natural approach is to apply the communication-efficient surrogate likelihood (CSL) framework \citep{wang2017efficient,jordan2019communication}. However, standard CSL is not directly applicable to the contamination model \ref{eq:contamination_model} because the local and global curvature terms associated with the contamination component have incompatible structures and scales. A detailed discussion is provided in Appendix \ref{app:compare}. Therefore, developing a communication-efficient distributed framework under data corruption remains a nontrivial and underexplored problem.

To address these challenges, we propose D4R, a unified framework for robust multivariate regression with distributed and contaminated data. Our main \textbf{contributions} are summarized as follows: 1) A communication-efficient distributed framework for robust reduced-rank regression is proposed. This approach exploits the underlying low-rank structure and accommodates outliers in decentralized settings. 2) To handle the coupling between row-sparse contamination and low-rank coefficients, we construct a block-diagonal surrogate that keeps contamination estimation local and yields a closed-form rank-constrained update from the aggregated adjusted gradients. 3) We show how local contamination estimation errors affect the rank-constrained updates and derive a nonasymptotic Frobenius error bound for the shared coefficient matrix after finitely many communication rounds.

\noindent \emph{Notations.} For a positive integer $d$, let $[d]=\{1,\ldots,d\}$. For nonnegative quantities $a$ and $b$, we write $a\lesssim b$ (resp. $a\gtrsim b$) if $a\le Cb$ (resp. $a\ge Cb$) for some positive constant $C$ independent of the problem dimensions, and $a\asymp b$ if both $a\lesssim b$ and $a\gtrsim b$ hold. The notation $\mathcal O(b)$ denotes a quantity whose absolute value is bounded by $cb$ for some universal constant $c>0$. We write $a\vee b=\max\{a,b\}$. For a vector $\bs a$, $\|\bs a\|_2$ denotes its Euclidean norm. For a matrix $\bs A$, $\bs A_{i\cdot}$ denotes the $i$-th row of $\bs A$, and for an index set $\mathcal J$, $\bs A_{\mathcal J\cdot}$ denotes the submatrix formed by the rows indexed by $\mathcal J$. Moreover, $\|\bs A\|_F$, $\operatorname{rank}(\bs A)$, and $\operatorname{tr}(\bs A)$ denote its Frobenius norm, rank, and trace, respectively. Let $\|\bs A\|_{2,0}=|\{i:\|\bs A_{i\cdot}\|_2\neq0\}|$ be the number of nonzero rows of $\bs A$. For conformable matrices $\bs A$ and $\bs B$, let $\langle\bs A,\bs B\rangle=\operatorname{tr}(\bs A^\top\bs B)$. Let $\bs I_d$ and $\bs 0_{a\times b}$ denote the $d\times d$ identity matrix and the $a\times b$ zero matrix, respectively. For a full-column-rank matrix $\bs A$, define $P_{\bs A}=\bs A(\bs A^\top\bs A)^{-1}\bs A^\top$. For a symmetric matrix $\bs A$, $\Lambda_{\min}(\bs A)$ and $\Lambda_{\max}(\bs A)$ denote its smallest and largest eigenvalues. We use $\mathbf 1(\cdot)$ for the indicator function and $\|\cdot\|_{\psi_2}$ for the sub-Gaussian Orlicz norm. Let $c$, $c'$, and $C$ be positive constants whose values may vary from time to time.

\section{Related Work}
\paragraph{Low-rank Modeling.}
The low-rank assumption is widely adopted in multivariate modeling to reduce model complexity and improve statistical efficiency \citep{negahban2012restricted,cho2022multivariate,zhu2022high}. Reduced-rank regression \citep{anderson1951estimating} achieves this by restricting the rank of the coefficient matrix; see \cite{trendafilov2025overview} for a recent overview. The nuclear norm and Schatten $p$-norms are also commonly employed to promote low-rank structure in the coefficient matrix \citep{nie2012low,wang2025regularized}. However, these methods can be sensitive to outliers, which may distort coefficient estimation and obscure the underlying low-rank structure \citep{guo2018low}.

\paragraph{Adversarial Contamination.}
In centralized settings, robust losses such as the Huber loss are widely used to mitigate the influence of contaminated observations \citep{huber1973robust}. Motivated by the connection between robust losses and sparse mean-shift formulations \citep{donoho2016high}, \citet{she2017robust} developed a robust reduced-rank regression framework that represents contamination through a sparse additive response component, enabling simultaneous low-rank estimation and outlier detection. Related robust low-rank methods have been developed for trace regression, matrix completion, and sparse reduced-rank regression \citep{sasai2020adversarial, thompson2020outlier, tan2023sparse}. However, these methods rely on centralized data access and do not address settings in which contaminated observations are distributed across multiple machines.

\paragraph{Communication-Efficient Distributed Learning.}
Communication-efficient distributed learning aims to approximate full-sample estimators without pooling raw data on a central machine \citep{wang2017efficient, lee2017communication}. A representative approach is communication-efficient surrogate likelihood, which constructs a central surrogate objective using local curvature information and aggregated gradients from distributed machines \citep{jordan2019communication}. In the context of reduced-rank regression, \citet{chen2022distributed} proposed an iterative distributed algorithm and established oracle-rate guarantees after finitely many communication rounds.  Extending these surrogate-based methods to robust low-rank estimation, however, is nontrivial due to the simultaneous presence of low-rank structure and data contamination.

\paragraph{Robust Distributed Learning.}
Distributed methods for vector-valued parameters address sample-wise contamination \citep{luo2022distributed,ma2025sparse}, including the surrogate approach of \citet{liu2026distributed} for contaminated scalar responses. For multivariate responses, quantile reduced-rank regression \citep{chen2022robust} and adaptive Huber matrix regression \citep{wang2025regularized} primarily address heavy-tailed errors. Robust aggregation addresses failures at the machine level \citep{chen2017distributed,yin2018byzantine,tu2023byzantine}. In distributed reduced-rank regression with heterogeneous data \citep{chen2022distributed}, the rank constraint already couples the coefficients across responses. When responses are also subject to row-sparse contamination, errors in the local contamination estimates enter the aggregated gradient and affect the shared rank-constrained update. D4R uses a block-diagonal surrogate to keep contamination estimation local, and our analysis bounds how these local errors contribute to the Frobenius error of the shared coefficient estimate.

\section{D4R Framework}\label{sec:method}

In this section, we develop the \textbf{D}istributed \textbf{R}obust \textbf{R}educed-\textbf{R}ank \textbf{R}egression (D4R) framework for large-scale multivariate regression under data contamination. Throughout this paper, we assume that the true coefficient matrix $\bs B^*$ satisfies $\mathrm{rank}(\bs B^*) \le r$. The full dataset $\{\bs x_i, \bs y_i \}_{i=1}^N$ is distributed across $m$ machines, with the $k$-th machine storing $(\bs X_{\mathcal{I}_k\cdot}, \bs Y_{\mathcal{I}_k\cdot}),$
where $|\mathcal{I}_k|=n$, $\cup_{k=1}^m \mathcal{I}_k = \{1, \dots, N\}$ and $\mathcal{I}_{k_1} \cap \mathcal{I}_{k_2} = \emptyset$ for  $k_1 \neq k_2$. Suppose the contamination at the $k$-th machine is $o_k$-row-sparse, meaning that $\|\bs C_{\mathcal{I}_k\cdot}^*\|_{2,0} = o_k$ for some $0 \le o_k < n$. Let $O=\sum_{k=1}^m o_k$ be the total number of corrupted observations.

If all data were centrally available, the full-sample empirical loss would be
\begin{equation}
    \mathcal{L}_\mathrm{full}(\Bar{\bs B}) = \frac{1}{2N} \| \bs Y -\bs X \bs B - \sqrt{N} \bs C\|_F^2,
\end{equation}
where $\Bar{\bs B}=[\bs B^\top, \bs C^\top]^\top\in \mathbb{R}^{(p+N)\times q}$. Since pooling the raw data is costly, we construct a communication-efficient surrogate for this objective.

Without loss of generality, we designate machine 1 as the central machine. It exchanges summary information with the other $m-1$ machines. The model of the central machine is
\begin{equation}
    \bs Y_{\mathcal{I}_1\cdot} = \bs X_{\mathcal{I}_1\cdot} \bs B^* + \sqrt{N} \bs C^*_{\mathcal{I}_1\cdot} +  \bs{\mathcal{E}}_{\mathcal{I}_1\cdot},
\end{equation}
with the corresponding local empirical loss
\begin{equation}
    \mathcal{L}_1(\Bar{\bs B})=\frac{1}{2n}\| \bs Y_{\mathcal{I}_1\cdot} - \bs X_{\mathcal{I}_1 \cdot} \bs B - \sqrt{N} \bs C_{\mathcal{I}_1\cdot}\|_F^2.
\end{equation}

It is natural to consider the CSL method \citep{jordan2019communication} to estimate $\Bar{\bs B}^* = [\bs B^{*\top} \ \bs C^{*\top}]^\top$ by approximating the higher-order derivatives of $\mathcal{L}_{\mathrm{full}}$ with those of $\mathcal{L}_1$. However, for vector-valued models under data contamination, the standard CSL construction suffers from fundamental structural and scaling mismatches between the high-order derivatives of $\mathcal{L}_{\mathrm{full}}$ and $\mathcal{L}_1$ \citep{liu2026distributed}. The same problem arises here due to the coupled parameter structure of $\bs B$ and $\bs C$. Appendix \ref{app:compare} gives a detailed comparison. We therefore use the following refined  block-diagonal surrogate Hessian, which removes the structural and scaling mismatches induced by the contamination component:
\begin{equation}
    \Bar{\bs H}=\begin{pmatrix}
\frac{\bs{X}_{\mathcal{I}_1\cdot}^\top \bs{X}_{\mathcal{I}_1\cdot}}{n} & \bs 0_{p \times N} \\
\bs 0_{N \times p} & \bs{I}_N
\end{pmatrix}.
\end{equation}
A detailed justification is provided in Appendix \ref{app:compare}. This gives the following surrogate loss
\begin{equation}\label{eq:surr}
\begin{split}
    \Tilde{\mathcal{L}}(\Bar{\bs B}) =& \mathcal{L}_{\mathrm{full}}(\Bar{\bs B}^-) + \langle \nabla \mathcal{L}_{\mathrm{full}}(\Bar{\bs B}^-), \Bar{\bs B} - \Bar{\bs B}^- \rangle + \frac{1}{2}\mathrm{tr}\{(\Bar{\bs B} - \Bar{\bs B}^-)^\top \Bar{\bs H} (\Bar{\bs B} - \Bar{\bs B}^-)\}\\
    =& -\frac{1}{N} \mathrm{tr}\left( (\bs X \bs B + \sqrt{N} \bs C)^\top (\bs Y - \bs X \bs B^- - \sqrt{N} \bs C^-) \right) \\
& + \frac{1}{2n}\|\bs X_{\mathcal{I}_1\cdot} (\bs B - \bs B^-)\|_F^2 + \frac{1}{2}\|\bs C - \bs C^-\|_F^2+ \mathrm{const},
\end{split}
\end{equation}
where $\mathrm{const}$ collects all terms independent of the current parameter $\Bar{\bs B}$. The block-diagonal matrix $\Bar{\bs H}$ removes the quadratic cross-term between $\bs B$ and $\bs C$, making the surrogate separable with respect to the two parameter blocks. This separability enables each machine to update its local contamination parameters $\bs C_{\mathcal{I}_k\cdot}$ in parallel, while allowing the central machine to update $\bs B$ without requiring synchronous estimates of $\bs C$. In contrast to vector-valued models, where simple scalar thresholding suffices, optimizing $\bs B$ and $\bs C$ poses nontrivial algorithmic challenges, namely, enforcing the low-rank structure of $\bs B$ and the row-wise sparsity of $\bs C$.

Building on the surrogate formulation, we now introduce the corresponding distributed optimization framework and algorithmic procedure. The optimization with respect to the row-sparse contamination matrix $\bs C$ is fully local. To facilitate this, define the row-wise hard-thresholding operator $\mathcal{H}_\lambda : \mathbb{R}^{v \times q} \to \mathbb{R}^{v \times q}$
\begin{equation}
    \left(\mathcal{H}_\lambda(\bs A)\right)_{i\cdot} := \bs A_{i\cdot} \times \mathbf{1} \left( \|\bs A_{i\cdot}\|_2 \ge \lambda \right),
\end{equation}
for $\bs A \in \mathbb{R}^{v \times q}$ and $i \in [v]$. Accordingly, each machine updates its local contamination matrix via
\begin{equation}\label{eq:local_update}
        \bs C_{\mathcal{I}_k\cdot}^{(t-1)} = \mathcal{H}_{\lambda_k^{(t-1)}}\left(\frac{\bs Y_{\mathcal{I}_k \cdot} - \bs X_{\mathcal{I}_k \cdot} \bs B^{(t-1)}}{\sqrt{N}}\right).
\end{equation}
From an optimization perspective, this hard-thresholding update can be interpreted through the $\bs C$-block of the surrogate loss in \eqref{eq:surr}. Specifically, with $\bs B$ fixed at $\bs B^{(t-1)}$, the $\bs C$-dependent part of the surrogate in \eqref{eq:surr}, together with the local $\ell_{2,0}$ penalty, give the following subproblem on the $k$-th machine
\begin{equation}
\begin{split}
    \min_{\bs C_{\mathcal{I}_k\cdot}}& \frac{1}{2} \left\| \bs C_{\mathcal{I}_k\cdot} - \frac{\bs Y_{\mathcal{I}_k \cdot} - \bs X_{\mathcal{I}_k \cdot} \bs B^{(t-1)}}{\sqrt{N}} \right\|_F^2 + \frac{(\lambda_k^{(t-1)})^2}{2} \|\bs C_{\mathcal{I}_k\cdot}\|_{2,0}.
\end{split}
\end{equation}
Hence, applying $\mathcal{H}_{\lambda_k^{(t-1)}}$ is not an ad hoc heuristic, but corresponds to an exact proximal update associated with this localized subproblem. The regularization parameters $\{\lambda_k^{(t-1)}\}_{k\in[m]}$ are adaptively updated across communication rounds, with their explicit expressions specified in Theorem \ref{thm:round_U_error}. The practical choices are discussed in Section \ref{sec:exp}.

On the other hand, to efficiently solve for $\bs B^{(t)}$ on the central machine, we rewrite the surrogate loss $\Tilde{\mathcal{L}}$ as a quadratic objective in $\bs B$, yielding the following equivalent optimization problem
\begin{equation}\label{eq:prob_B}
    \min_{\mathrm{rank}(\bs B)\le r} Q(\bs B;\bs B^{(t-1)}) := \frac{1}{2n}\| \bs M_{\bs B}^{(t-1)} - \bs X_{\mathcal{I}_1\cdot} \bs B\|_F^2,
\end{equation}
where the pseudo-response matrix $\bs M_{\bs B}^{(t-1)}$ is defined as
\begin{equation}
\begin{split}
    &\bs M_{\bs B}^{(t-1)}:= \bs X_{\mathcal{I}_1\cdot} \bs B^{(t-1)} + \bs X_{\mathcal{I}_1\cdot} \hat{\bs \Sigma}_1^{-1} \left[ \frac{1}{N} \bs X^\top \left(\bs Y - \bs X \bs B^{(t-1)}-\sqrt{N} \bs C^{(t-1)}\right) \right],
\end{split}
\end{equation}
and $\hat{\bs \Sigma}_1 = \frac{1}{n} \bs X_{\mathcal{I}_1\cdot}^\top \bs X_{\mathcal{I}_1\cdot}$ represents the local sample covariance matrix of the central machine.
Assuming that $\hat{\bs\Sigma}_1$ is invertible, a global minimizer of \eqref{eq:prob_B} admits a closed-form solution \citep{reinsel1998multivariate}. Consequently, the update rule for $\bs B^{(t)}$ is given by
\begin{equation}\label{eq:update_B}
    \bs B^{(t)} = \left(\bs X_{\mathcal{I}_1\cdot}^\top \bs X_{\mathcal{I}_1\cdot}\right)^{-1}\bs X_{\mathcal{I}_1\cdot}^\top \bs M_{\bs B}^{(t-1)} P_{V(\bs X_{\mathcal{I}_1 \cdot}, \bs M_{\bs B}^{(t-1)},r)},
\end{equation}
where $V(\bs X_{\mathcal{I}_1 \cdot}, \bs M_{\bs B}^{(t-1)},r)$ is formed by the leading $r$ eigenvectors of  $\bs{M_{\bs B}^{(t-1)\top}} P_{\bs X_{\mathcal{I}_1\cdot}}\bs{M_{\bs B}^{(t-1)}}$.

We initialize $\bs B^{(0)}=\bs 0_{p\times q}$.
The complete D4R procedure is provided in Algorithm~\ref{alg:dist_robust} of Appendix~\ref{sec:D4R_alg}. In each round, each remote worker receives the $pq$ entries of the coefficient matrix and sends the $pq$ entries of its adjusted gradient to the central machine. In total, D4R transmits $2(m-1)pq$ scalars per round. As shown in Corollary \ref{corr:finite_rounds}, D4R attains the desired statistical accuracy within a constant number of communication rounds.

An explicit projection of the response would cost \(\mathcal O(N^2q)\) operations in the centralized update and \(\mathcal O(n^2q)\) in D4R. These costs can be avoided by using a thin QR factorization. For the centralized robust reduced-rank regression estimator \citep{she2017robust}, write \(\bs X=\bs Q\bs R\) and compute \(\bs Q^\top(\bs Y-\sqrt{N}\,\bs C)\), which requires \(\mathcal O(Npq)\) operations per iteration. A rank-\(r\) approximation of this \(p\times q\) matrix, followed by a triangular solve, yields the coefficient update. D4R follows the same approach using the central design matrix and pseudo-response in \eqref{eq:prob_B}. The one-time QR factorization costs \(\mathcal O(Np^2)\) for the centralized estimator and \(\mathcal O(np^2)\) for D4R. In each round, the machines compute their adjusted gradients independently, requiring \(\mathcal O(npq)\) operations per machine and \(\mathcal O(Npq)\) in total. The central machine then sums the gradients in \(\mathcal O(mpq)\) operations.

\section{Theoretical Analysis}
In this section, we study the theoretical properties of $\bs B^{(T)}$. We begin by introducing the assumptions required for our analysis.
\begin{assumption}\label{ass:design_noise}
Assume the design matrix $\bs{X} \in \mathbb{R}^{N \times p}$ is rowwise independent and sub-Gaussian: each row $\bs{X}_{i \cdot} \overset{d}{=} \bs{Z}_{i \cdot} \bs{\Sigma}^{1/2} \in \mathbb{R}^{1 \times p}$, where $\bs{Z}_{i \cdot} = (Z_{i1}, \cdots, Z_{ip}) \in \mathbb{R}^{1 \times p}$ and each $\bs Z_{i\cdot}$ is i.i.d. centered 1-sub-Gaussian vectors such that $\mathbb{E}(\bs{Z}_{i \cdot}^\top \bs{Z}_{i \cdot}) = \bs{I}_p$. The covariance matrix $\bs{\Sigma} \in \mathbb{R}^{p \times p}$ satisfies
\begin{equation}
    C_L \le \Lambda_{\min}(\bs{\Sigma}) \le \Lambda_{\max}(\bs{\Sigma}) \le C_U,
\end{equation}
where $C_U \ge C_L > 0$ are two constants.

The noise matrix $\bs{\mathcal{E}}=[\bs e_1,\bs e_2, \ldots, \bs e_N]^\top=\{e_{ij}\}_{i \in [N], j \in [q]} \allowbreak \in \mathbb{R}^{N \times q}$ has independent, centered, $\sigma$-sub-Gaussian entries. That is, for all $i \in [N], j \in [q]$, $\mathbb{E}[e_{ij}] = 0$ and  $\|e_{ij}\|_{\psi_2} \le \sigma$. Furthermore, $\bs{\mathcal{E}}$ is independent of $\bs{X}$.
\end{assumption}

\begin{assumption}\label{ass:sample_size}
    The full sample size $N=n \times m$ satisfies
    \begin{equation}
    N \ge C \big( m(p+\log n) + r(p+q) + O \log N \big),
\end{equation}
where $C > 0$ is a sufficiently large constant that depends only on $C_L$ and $C_U$.
\end{assumption}

These assumptions are standard in high-dimensional distributed learning.  Assumption~\ref{ass:design_noise} specifies sub-Gaussian tails for the design and noise and requires the population covariance to be well-conditioned \citep{wang2021cumulative,chen2022distributed,liu2026distributed}.
Assumption~\ref{ass:sample_size} imposes a sample-size requirement similar to those in existing distributed learning studies \citep{jordan2019communication,liu2026distributed}. Its implications for the problem dimensions and contamination levels are summarized below.

\begin{remark}
    Using $N=mn$, Assumption~\ref{ass:sample_size} can be equivalently written as
\[
C\left\{
\frac{p+\log n}{n}
+\frac{r(p+q)}{N}
+\frac{O\log N}{N}
\right\}\leq 1.
\]
In particular, this requires $n\gtrsim p+\log n$ and $r(p+q)\lesssim N$. The former ensures a sufficient local sample size for covariance estimation, whereas the latter depends on the total sample size $N$, allowing $q>n$ when the overall sample-size requirement is satisfied. Furthermore, the number of machines satisfies $m\lesssim N/(p+\log n)$, and the contamination proportion is bounded by $O/N\lesssim 1/\log N$.
\end{remark}

Under these assumptions, we first derive a one-round error bound.

\begin{proposition}\label{prop:one_round}
     Suppose Assumptions \ref{ass:design_noise} and \ref{ass:sample_size} hold. Let $e_{\bs B}^{(0)}:=\|\bs B^* - \bs B^{(0)}\|_F$. For each machine $k \in [m]$, choose
    \begin{equation}
        \begin{split}
            \lambda_k^{(0)}\asymp \sqrt{\frac{p}{ N (o_k\vee 1)}+\frac{\log N}{N}} e_{\bs B}^{(0)} + \sigma \frac{\sqrt{q}+\sqrt{\log N}}{\sqrt{N}}.
        \end{split}
    \end{equation}
    Then the estimator $\bs B^{(1)}$ after the first communication round satisfies
    \begin{equation}
    \begin{split}
        \|& \bs B^{(1)} - \bs B^*\|_F \lesssim (\sqrt{\frac{p+\log n}{n}}+\frac{O \log N}{N}) e_{\bs B}^{(0)} + \sigma (\sqrt{\frac{r(p+q+\log(2/\epsilon))}{N}} +\frac{qO + O \log N}{N}),
    \end{split}
    \end{equation}
    with probability at least $1-\epsilon -c' n^{-c}$, where $c,c' > 0$ are absolute constants.
\end{proposition}

Proposition~\ref{prop:one_round} decomposes the one-round estimation error into two terms. The first term reflects the contraction of the initialization error $e_{\bs B}^{(0)}$, with the contraction factor determined by the local sample size and the contamination level. The second term represents the intrinsic statistical error, consisting of the low-rank estimation error and the additional error induced by data contamination. Under the zero initialization, the initial error is \(e_{\bs B}^{(0)}=\|\bs B^*\|_F\). Consequently, for a fixed contraction factor, the number of rounds required for the initialization-dependent error to fall below the statistical error level grows logarithmically with the ratio of the initial error to the statistical error.

Building on Proposition~\ref{prop:one_round}, we next extend the one-round result to multiple communication rounds and establish an estimation error bound for $\bs B^{(T)}$.

\begin{theorem}\label{thm:round_U_error}
    Suppose Assumptions \ref{ass:design_noise} and \ref{ass:sample_size} hold. For every machine $k \in [m]$ and round $t\ge 0$, choose
    \begin{equation}
\begin{split}
    &\lambda_k^{(t)} \asymp \sqrt{\frac{p}{ N (o_k\vee 1)}+\frac{\log N}{N}}  \left( A \left( \sqrt{\frac{p+\log n}{n}} + \frac{O \log N}{N} \right) \right)^t e_{\bs B}^{(0)} + \sigma \frac{\sqrt{q}+\sqrt{\log N}}{\sqrt{N}}\\
    &\qquad \quad+ \sigma\sqrt{\frac{p}{ N (o_k\vee 1)}+\frac{\log N}{N}}  \left( \sqrt{\frac{r(p+q+\log(2/\epsilon))}{N}} + \frac{O(q+\log N)}{N} \right) ,
\end{split}
\end{equation}
    where $A$ is a constant depending only on $C_L$ and $C_U$. Then, after
\[
    T \asymp \frac{\log( e_{\bs B}^{(0)} / \sigma) + \log N - \log(\sqrt{N r (p+q)} + O\log N+qO)}{\log(N) - \log \left( \sqrt{N m (p+\log n)} + O\log N \right)}
\]
communication rounds, the estimator satisfies
    \begin{equation}
        \| \bs B^{(T)} - \bs B^*\|_F \lesssim \sigma (\sqrt{\frac{r(p+q+\log(2/\epsilon))}{N}} +\frac{O (q +\log N)}{N}),
    \end{equation}
    with probability at least $1-\epsilon -c' n^{-c}$, where $c,c' > 0$ are absolute constants.
\end{theorem}

Theorem~\ref{thm:round_U_error} gives a finite-round error bound under a fixed rank constraint and a threshold schedule that depends on the noise level, contamination, and initial estimation error. In practice, we select the local thresholds using hBIC and the rank bound using RSC, as described in Section~\ref{sec:exp:sim}.

For this data-driven procedure,
Proposition~\ref{prop:joint_support_rank} in
Appendix~\ref{app:support_rank_recovery} further establishes
support and rank recovery guarantees under additional
conditions on contamination separation, threshold-grid
coverage, and penalty calibration.

At fixed confidence, the bound recovers the Frobenius error rate of centralized reduced-rank regression in the absence of contamination \citep{bunea2011optimal}. With response contamination, including shifts chosen after observing the clean sample, it contains an additional term of order $\sigma O(q+\log N)/N$. This term scales linearly with the contamination proportion $O/N$, with the remaining factor depending on $q$ and $N$. The trends across ranks and contamination proportions in Figure~\ref{fig:sim_rank_contam}  are consistent with the bound.

\begin{corollary}\label{corr:finite_rounds}
    If there exist constants $\alpha_1 > 0$ and $\alpha_2 \in (0,1)$ such that
\begin{equation}
    e_{\bs B}^{(0)}/\sigma \le N^{\alpha_1},\max\{ m p, O  \} \le N^{\alpha_2},
\end{equation}
then the required number of communication rounds $T$ is bounded by an absolute constant.
\end{corollary}
Thus, D4R attains the error rate in Theorem~\ref{thm:round_U_error} after only a constant number of communication rounds.

\section{Numerical Experiments}\label{sec:exp}

\subsection{Simulation Studies}\label{sec:exp:sim}

\paragraph{Experimental setup.}
We generate data from model~\ref{eq:contamination_model} using $m=20$ machines, each with $n=200$ local samples, yielding a total sample size of $N=mn=4000$. We set $p=15$, $q=40$, and $\operatorname{rank}(\bs B^*)=3$. The coefficient matrix is generated by $\bs B^*=a\bs U\bs V^\top$, where $\bs U\in\mathbb{R}^{p\times r}$ and $\bs V\in\mathbb{R}^{q\times r}$ have i.i.d.\ $\mathcal{N}(0,1)$ entries and $a=1$. The rows of $\bs X$ are independently drawn from $\mathcal{N}(\bs 0,\bs\Sigma)$, with $\Sigma_{ij}=0.5^{|i-j|}$. For contamination, we randomly select an index set $\mathcal O\subset[N]$ with $|\mathcal O|/N=0.1$, set $\bs C^*_{\mathcal O^c\cdot}=\bs 0$, and draw the entries of $\bs C^*_{\mathcal O\cdot}$ independently from $\mathcal{N}(0,0.5^2)$.
We consider four noise distributions: (1) standard normal, $\mathcal{N}(0,1)$; (2) Laplace with location $0$ and scale $1/\sqrt{2}$; (3) scaled Student's $t$, $t_3/\sqrt{3}$; and (4) Cauchy with location $0$ and scale $0.5$. All results are reported as means, with standard errors (SEs) in parentheses, over 100 independent replications.

\paragraph{Competing methods and evaluation metrics.} Here, we consider the following competing methods: 1) \emph{Communication-Efficient Distributed Learning} (\textbf{Dist-CSL}, \citet{jordan2019communication}): We apply CSL to the joint parameter $(\bs B,\bs C)$, using nuclear-norm and $\ell_{2,1}$-norm penalties for the two blocks, respectively. 2) \emph{Distributed Robust Reduced Rank Regression with Quantile Loss} (\textbf{Dist-QRR}, \citet{chen2022robust}). 3) \emph{Distributed Estimation in Heterogeneous Reduced Rank Regression} (\textbf{Dist-RRR}, \citet{chen2022distributed}). 4) \textbf{DC-D4R}: A one-shot divide-and-conquer variant of D4R. Each machine alternates the $\bs C$-update in \eqref{eq:local_update} and the closed-form reduced-rank update for $\bs B$ until convergence.
The remote workers send a total of $(m-1)pq$ coefficient entries to the central machine for averaging.
5) \textbf{Full-sample}: An oracle benchmark that pools all samples and knows the support of $\bs C^*$ and the rank of $\bs B^*$. It uses the quadratic loss under exponentially tailed noise and the Huber loss under heavy-tailed noise.

Let $\hat{\bs B}$ denote the estimate from a given method and set $\bs\Delta=\hat{\bs B}-\bs B^*$. We report (i) the Frobenius error $\|\bs\Delta\|_F$, (ii) the maximum entrywise error $\|\bs\Delta\|_\infty=\max_{ij}|\hat B_{ij}-B^*_{ij}|$, (iii) the $\bs\Sigma$-norm error $\|\bs\Delta\|_\Sigma=\sqrt{\operatorname{tr}(\bs\Delta^\top\bs\Sigma\bs\Delta)}$, and (iv) the estimated rank $\hat r$.

\paragraph{Tuning parameter selection.}
For each candidate rank $\bar r\in\{1,2,\ldots,8\}$, we fit D4R under $\operatorname{rank}(\bs B)\leq \bar r$. At iteration $t$, machine $k$ selects $\lambda\in\{0.002,0.004,\ldots,1.198,2\}$ by minimizing a groupwise high-dimensional BIC (hBIC) adapted from \citet{wang2013calibrating}:
\begin{align}
    \mathrm{hBIC}(\bs C_{\mathcal{I}_k\cdot}^{(t)}) &= \log\!\big(\|\bs Y_{\mathcal{I}_k\cdot} - \bs X_{\mathcal{I}_k\cdot} {\bs B}^{(t)} - \sqrt{N}\,\bs C_{\mathcal{I}_k\cdot}^{(t)}\|_F^2\big) + \frac{\gamma_{\bs C} q \log n}{n}\,\|\bs C_{\mathcal{I}_k\cdot}^{(t)}\|_{2,0}.
\end{align}
We evaluate hBIC only for candidates with at most $s_{\max}<n$ nonzero rows and a positive residual sum of squares. We include the zero contamination estimate when the current residual matrix is nonzero. Otherwise, we set the contamination estimate to zero without evaluating hBIC.

After fitting D4R for all candidate ranks, we select the final rank using the rank selection criterion (RSC) of \citet{bunea2011optimal}:
\begin{equation}
    \mathrm{RSC}(\bar{r}) = \|\bs Y - \bs X \hat{\bs B}(\bar{r}) - \sqrt{N}\,\hat{\bs C}(\bar{r})\|_F^2 + \mu\, \bar{r},
\end{equation}
where $\mu=\gamma_{\bs B}(N+q)$. We set $\gamma_{\bs C}=2$ and $\gamma_{\bs B}=1$ and choose the rank with the smallest $\mathrm{RSC}(\bar r)$. Fits for different candidate ranks are independent and can be run in parallel. Theoretical guarantees for the hBIC/RSC selection procedure
under additional conditions are provided in
Proposition~\ref{prop:joint_support_rank} of
Appendix~\ref{app:support_rank_recovery}.

\paragraph{Effect of noise types.}
Table~\ref{tab:sim41_noise} reports the four metrics under normal and Cauchy noise; results for Laplace and $t_3$ noise are in Appendix \ref{app:noise_type}. Under Normal noise, D4R matches the Full-sample oracle across all metrics and correctly recovers the true rank. In contrast, Dist-CSL breaks down, Dist-QRR exhibits persistent bias due to nuclear-norm soft-thresholding, and Dist-RRR substantially overestimates the rank. Under Cauchy noise, D4R has the lowest reported estimation errors among the non-oracle methods. Its mean Frobenius error is $1.552$, compared with $0.768$ for the full-sample oracle, which uses Huber loss and knows the true contamination support and coefficient rank. DC-D4R is competitive under Normal noise but less stable under Cauchy noise, highlighting the limitation of one-shot averaging. Additional results in Appendix \ref{app:noise_type} show that D4R nearly perfectly detects contaminated rows under Normal, Laplace, and $t_3$ noise and retain near-perfect recall under Cauchy noise, with lower precision due to extreme Cauchy observations being detected as outliers.

\begin{table*}[htbp]
\centering
\scriptsize
\setlength{\tabcolsep}{4pt}
\caption{Estimation accuracy of all competing methods under normal and Cauchy noise. Entries are mean (SE) over 100 replications; bold marks the best non-oracle result.}
\begin{tabular}{ll cccc cccc}
\toprule
& & \multicolumn{4}{c}{Normal} & \multicolumn{4}{c}{Cauchy} \\
\cmidrule(lr){3-6}\cmidrule(lr){7-10}
Method & &  $\|\bs \Delta\|_F$ & $\|\bs \Delta\|_\infty$ & $\|\bs \Delta\|_\Sigma$ & $\hat{r}$ & $\|\bs \Delta\|_F$ & $\|\bs \Delta\|_\infty$ & $\|\bs \Delta\|_\Sigma$ & $\hat{r}$ \\
\midrule
Full-sample & & 0.238(0.002) & 0.037(0.001) & 0.207(0.001) & 3.0(0.0) & 0.768(0.006) & 0.120(0.002) & 0.670(0.004) & 3.0(0.0) \\
D4R         & & \textbf{0.240}(0.002) & \textbf{0.038}(0.001) & \textbf{0.209}(0.001) & \textbf{3.0}(0.0) & \textbf{1.552}(0.014) & \textbf{0.251}(0.004) & \textbf{1.351}(0.008) & \textbf{3.0}(0.0) \\
DC-D4R      & & 0.394(0.011) & 0.060(0.002) & 0.320(0.008) & 4.8(0.2) & 2.482(0.089) & 0.371(0.014) & 2.037(0.067) & 4.6(0.2) \\
Dist-CSL    & & 3.283(0.244) & 0.533(0.047) & 2.743(0.197) & 3.9(0.1) & 3.953(0.203) & 0.645(0.035) & 3.446(0.162) & 3.0(0.0) \\
Dist-QRR    & & 2.342(0.131) & 0.485(0.032) & 1.863(0.103) & 3.2(0.1) & 2.779(0.128) & 0.564(0.033) & 2.210(0.100) & 3.1(0.0) \\
Dist-RRR    & & 5.411(0.143) & 0.751(0.030) & 4.244(0.115) & 15.0(0.0) & 8.002(0.199) & 1.162(0.054) & 6.348(0.160) & 15.0(0.0) \\
\bottomrule
\end{tabular}
\label{tab:sim41_noise}
\end{table*}

\begin{table*}[ht]
\centering
\scriptsize
\caption{Test MSE of all methods on the Airline SIR and Beijing PM2.5 datasets across different contamination proportions. Entries are mean (SE) over 100 train/test splits; bold marks the best result among distributed methods.}
\begin{tabular}{llcccccc}
\toprule
Dataset & $O/N$ & D4R & DC-D4R & Dist-CSL & Dist-QRR & Dist-RRR & Centralized 4R \\
\midrule
Airline SIR
 & 0.05 & 0.851(0.001) & \textbf{0.850}(0.001) & 0.859(0.004) & 0.991(0.007) & 1.293(0.022) & 0.831(0.005) \\
($N_{\mathrm{total}}=20{,}000$
 & 0.10 & 0.851(0.001) & \textbf{0.850}(0.001) & 0.870(0.008) & 0.978(0.005) & 1.721(0.041) & 0.830(0.004) \\
$p=10,\ q=5$
 & 0.15 & 0.851(0.001) & \textbf{0.850}(0.001) & 2.182(0.051) & 0.988(0.009) & 2.106(0.052) & 0.832(0.005) \\
$m=10$)
 & 0.20 & \textbf{0.851}(0.001) & \textbf{0.851}(0.001) & 2.634(0.065) & 0.982(0.008) & 2.501(0.071) & 0.833(0.004) \\
\midrule
Beijing PM2.5
 & 0.05 & \textbf{0.595}(0.003) & 0.597(0.003) & 1.115(0.024) & 0.695(0.004) & 1.467(0.033) & 0.632(0.009) \\
($N_{\mathrm{total}}=7137$
 & 0.10 & \textbf{0.595}(0.003) & 0.599(0.003) & 2.250(0.056) & 0.697(0.004) & 2.160(0.050) & 0.633(0.009) \\
$p=17,\ q=12$
 & 0.15 & \textbf{0.595}(0.003) & 0.599(0.003) & 3.268(0.114) & 0.697(0.005) & 3.082(0.122) & 0.635(0.009) \\
$m=10$)
 & 0.20 & \textbf{0.596}(0.003) & 0.599(0.003) & 4.073(0.143) & 0.697(0.005) & 3.536(0.121) & 0.640(0.009) \\
\bottomrule
\end{tabular}
\label{tab:real_100rep}
\end{table*}

\begin{figure}[t]
\centering
\includegraphics[width=0.8\linewidth]{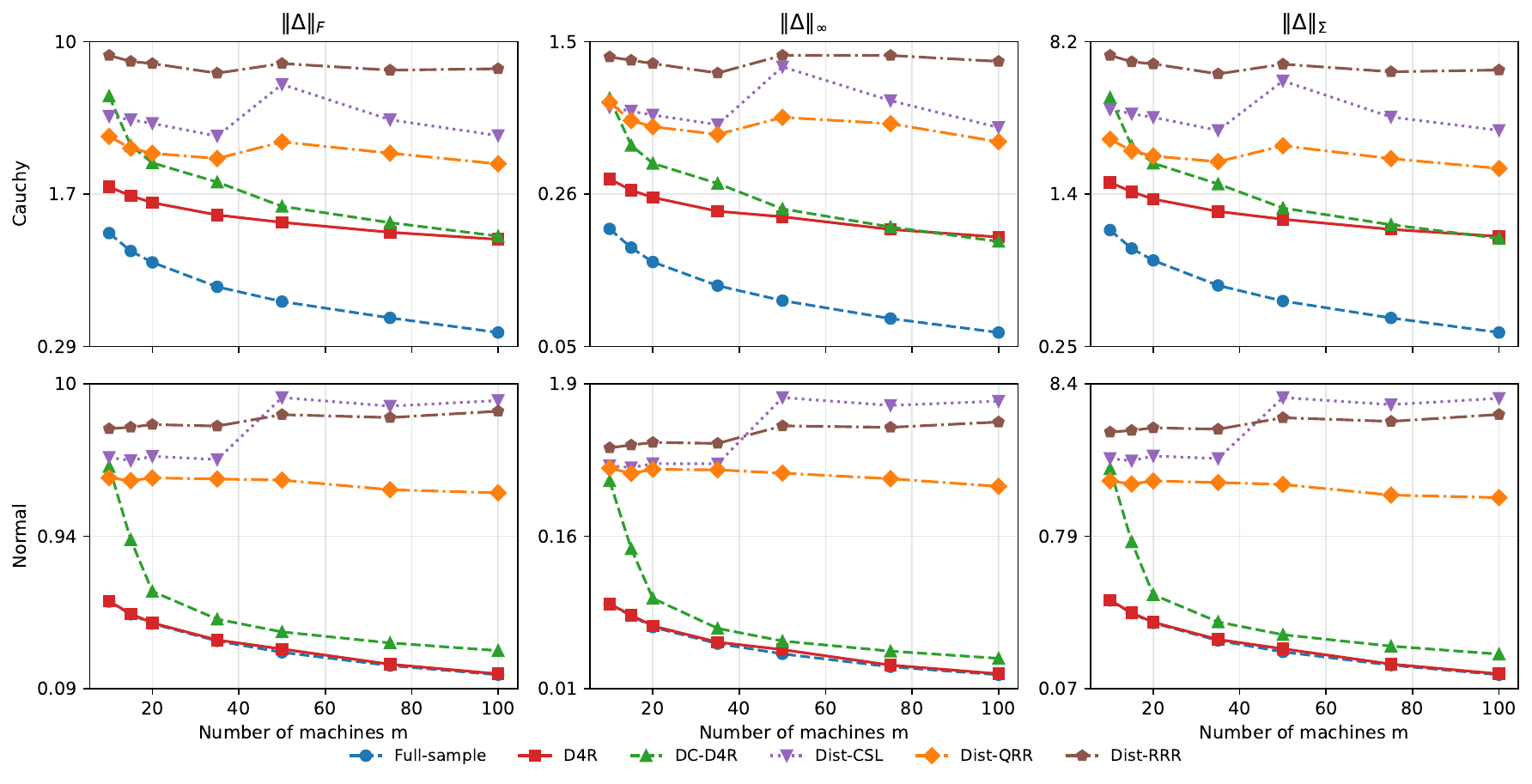}
\caption{Effect of the number of machines $m$ under Normal noise, with the local sample size fixed at $n=200$.}
\label{fig:sim_machines}
\end{figure}

\paragraph{Effect of number of machines.}
Figure~\ref{fig:sim_machines} varies the number of machines $m$ over $\{10,15,20,35,50,\allowbreak 75,100\}$ with the local sample size $n=200$ fixed. As $N=nm$ increases, D4R and DC-D4R both improve, with D4R approaching the Full-sample oracle more rapidly. In contrast, Dist-CSL and Dist-RRR show limited improvement as the number of machines increases. This advantage reflects the iterative refinement of the global estimate through multiple communication rounds, compared with one-shot averaging in DC-D4R.

For the above two experiments, paired Wilcoxon signed-rank tests reported in Appendix \ref{app:stat_sign} confirm that the improvements of D4R over the competing methods are statistically significant.

\begin{figure}[t]
\centering
\includegraphics[width=0.8\linewidth]{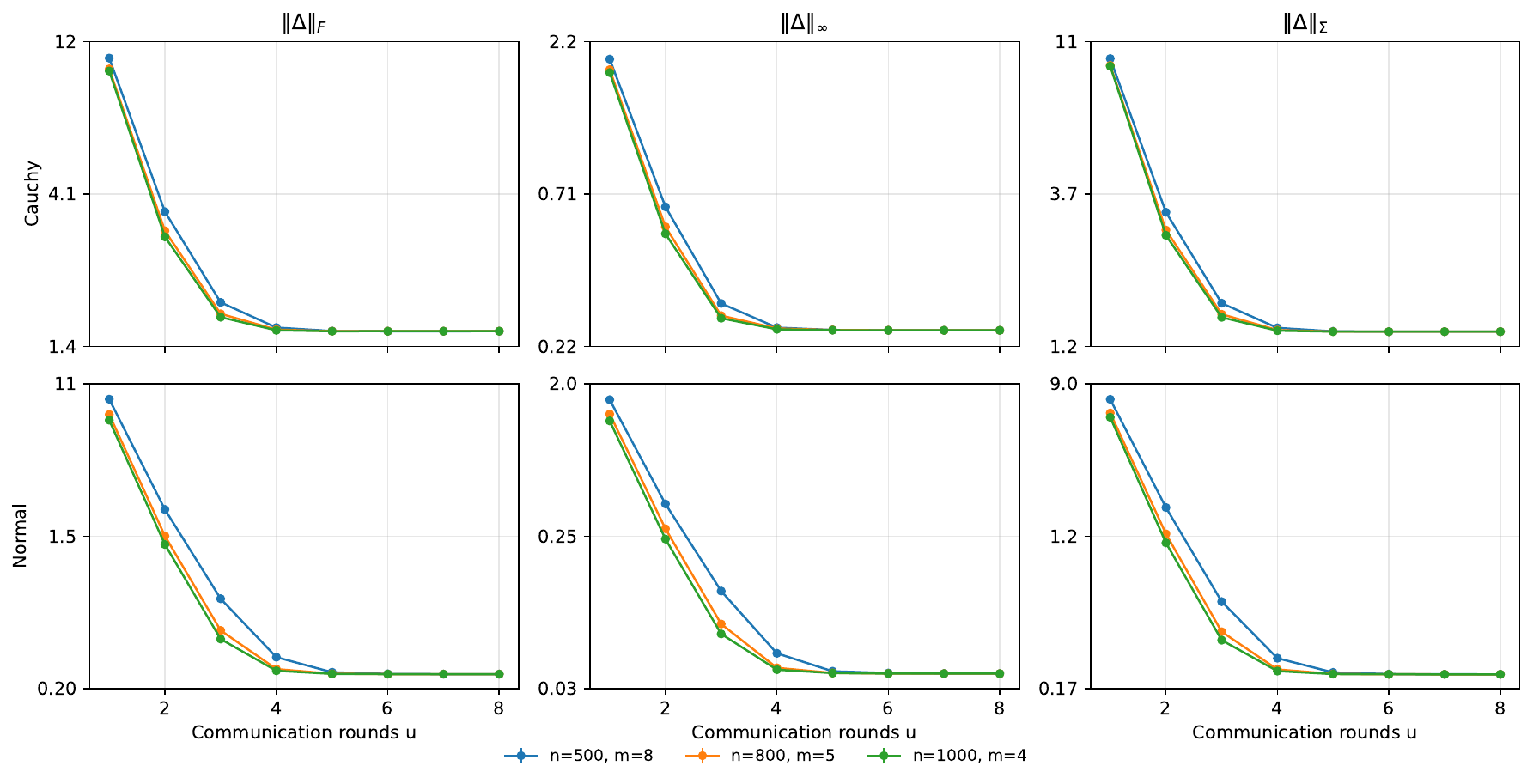}
\caption{D4R convergence across communication rounds for three $(n,m)$ configurations with fixed $N=4000$. The estimation error decreases approximately geometrically and approaches its limiting level within five rounds, with larger local sample sizes yielding faster convergence.}
\label{fig:sim_rounds}
\end{figure}

\paragraph{Effect of communication rounds.}
Figure~\ref{fig:sim_rounds} reports the Frobenius estimation error of D4R over rounds $u=1,\ldots,8$ for three configurations with the same total sample size $N=4000$: $(n,m)=(500,8)$, $(800,5)$, and $(1000,4)$. We use $O/N=0.10$ and Normal noise. The error decreases approximately geometrically and all three curves stabilize within $5$ rounds, consistent with Corollary~\ref{corr:finite_rounds}. Larger local sample sizes lead to faster convergence, as predicted by the dependence of the contraction factor on $n$ in Proposition~\ref{prop:one_round}, with $(1000,4)$ exhibiting the steepest initial error reduction. A comparison of D4R and Dist-CSL at matched communication
volumes is provided in Appendix~\ref{app:matched_communication}.

\paragraph{Additional studies.} Simulations examining the effects of the contamination proportion $O/N$ and signal strength $a$, together with a computational time comparison, are provided in Appendices \ref{app:outlier_prop}, \ref{app:signal} and \ref{app:time}.

\subsection{Real Data Studies}\label{sec:exp:real}

We further evaluate D4R on four real datasets in distributed settings with row-wise response contamination.

\paragraph{Datasets and preprocessing.}

We consider four datasets. (i) \emph{Airline SIR} ($N_{\mathrm{total}}=20{,}000$, $p=10$, $q=5$): 2008 U.S. domestic flight records, with arrival delay converted into five equal-frequency slice indicators following the SIR construction of \citet{chen2022distributed}. (ii) \emph{Beijing PM2.5} ($N_{\mathrm{total}}=7137$, $p=17$, $q=12$): hourly measurements from twelve monitoring stations in 2016 \citep{zhang2017cautionary}. The station-specific PM2.5 concentrations are responses, and the covariates include station-averaged meteorological variables, wind direction, and cyclical time features. (iii) \emph{Facebook Live} ($N_{\mathrm{total}}=7050$, $p=7$, $q=8$): data from Thai Facebook Live sellers \citep{dehouche2020dataset}, with post characteristics as covariates and \texttt{log1p}-transformed engagement measures as responses. (iv) \emph{Facebook Metrics} ($N_{\mathrm{total}}=495$, $p=9$, $q=12$): data from a cosmetics brand's Facebook page \citep{moro2016predicting}, with post characteristics as covariates and engagement metrics as responses.

The Beijing PM2.5, Facebook Live, and Facebook Metrics datasets are available from the UCI Machine Learning Repository, whereas the Airline data are from the 2009 ASA Data Expo \citep{wickham2011asa}. These datasets cover diverse sample sizes and multivariate response structures, providing complementary real-data settings for evaluating distributed estimation. For each dataset, we horizontally partition the training samples across machines to construct a distributed environment. Then we standardize $\bs X$ and $\bs Y$ and use a random 70\%/30\% train/test split.

\paragraph{Experimental setup.} We divide the training data evenly across $m$ machines. To compare the robustness of different methods, we randomly contaminate $O/N\in\{0.05,0.10,0.15,0.20\}$ of the training observations. Following model~\ref{eq:contamination_model}, we add row-sparse contamination by setting $\bs Y_{i\cdot}\leftarrow \bs Y_{i\cdot}+\sqrt{N} \mathbf{1}_q$ for each selected observation. For each dataset and contamination level, we repeat the experiment over 100 random train/test splits and report mean test MSE and corresponding SEs.
We additionally include the centralized robust reduced-rank regression estimator of \citet{she2017robust}, denoted by Centralized 4R, as a benchmark.

\paragraph{Results.} Table~\ref{tab:real_100rep} reports results for Airline SIR and Beijing PM2.5. Results for the remaining datasets are in Appendix \ref{app:real_data} and show a similar pattern.
Among distributed methods, D4R achieves the best or near-best performance across all contamination levels, with little change in test MSE as contamination increases.
 DC-D4R nearly matches D4R on Airline SIR but is slightly worse on Beijing PM2.5. This is consistent with the relatively large local sample sizes in our real-data settings, which yields accurate local estimates before averaging. In contrast, Dist-CSL and Dist-RRR deteriorate markedly as contamination ratio increases. Dist-QRR is less sensitive to contamination but remains less accurate than D4R.

\section{Conclusion}

In this paper, we proposed D4R, a distributed robust reduced-rank regression framework for large-scale multivariate data with anomalous observations. A row-sparse contamination model and a refined surrogate allow D4R to jointly estimate the low-rank coefficient matrix while detecting contaminated observations in a distributed setting. Under standard sub-Gaussian conditions, D4R attains the target nonasymptotic error rate after a constant number of communication rounds. Extensive numerical studies demonstrated the robustness and efficiency of D4R relative to existing alternatives. A limitation of the current analysis is the assumption of balanced data partitions across machines. With unequal sample sizes, the central machine can weight each worker's average adjusted gradient by its share of the total sample. Extending the analysis to broader federated learning settings with heterogeneous client sample sizes and data distributions is a promising direction for future research.

\bibliographystyle{plainnat}
\bibliography{references}

@incollection{zhi2013network,
  title={Network-based analysis of multivariate gene expression data},
  author={Zhi, Wei and Minturn, Jane and Rappaport, Eric and Brodeur, Garrett and Li, Hongzhe},
  booktitle={Statistical Methods for Microarray Data Analysis: Methods and Protocols},
  pages={121--139},
  year={2013},
  publisher={Springer}
}

@article{senneret2016covariance,
  title={Covariance versus precision matrix estimation for efficient asset allocation},
  author={Senneret, Marc and Malevergne, Yannick and Abry, Patrice and Perrin, Gerald and Jaffres, Laurent},
  journal={IEEE Journal of Selected Topics in Signal Processing},
  volume={10},
  number={6},
  pages={982--993},
  year={2016},
  publisher={IEEE}
}

@book{vershynin2018high,
  title={High-dimensional probability: An introduction with applications in data science},
  author={Vershynin, Roman},
  volume={47},
  year={2018},
  publisher={Cambridge university press}
}

@misc{vershynin2010introduction,
  title         = {Introduction to the Non-Asymptotic Analysis of Random Matrices},
  author        = {Vershynin, Roman},
  year          = {2010},
  eprint        = {1011.3027},
  archivePrefix = {arXiv}
}

@article{jordan2019communication,
  title={Communication-Efficient Distributed Statistical Inference},
  author={Jordan, Michael I and Lee, Jason D and Yang, Yun},
  journal={Journal of the American Statistical Association},
  volume={114},
  number={526},
  year={2019}
}

@article{she2017robust,
  title={Robust reduced-rank regression},
  author={She, Yiyuan and Chen, Kun},
  journal={Biometrika},
  volume={104},
  number={3},
  pages={633--647},
  year={2017},
  publisher={Oxford University Press}
}

@article{liu2026distributed,
  title={Distributed learning with adversarial contamination: an efficient and optimal approach based on dynamic regularization},
  author={Liu, Shixiang and Zhao, Delin and Yang, Hanming},
  journal={Statistics and Computing},
  volume={36},
  number={4},
  pages={150},
  year={2026},
  publisher={Springer}
}

@book{reinsel1998multivariate,
  title={Multivariate reduced-rank regression},
  author={Reinsel, Gregory C and Velu, Raja P},
  year={1998},
  publisher={Springer}
}

@article{chen2022distributed,
  title={Distributed estimation in heterogeneous reduced rank regression: With application to order determination in sufficient dimension reduction},
  author={Chen, Canyi and Xu, Wangli and Zhu, Liping},
  journal={Journal of Multivariate Analysis},
  volume={190},
  pages={104991},
  year={2022},
  publisher={Elsevier}
}

@article{negahban2012restricted,
  title={Restricted strong convexity and weighted matrix completion: Optimal bounds with noise},
  author={Negahban, Sahand and Wainwright, Martin J},
  journal={The Journal of Machine Learning Research},
  volume={13},
  number={1},
  pages={1665--1697},
  year={2012},
  publisher={JMLR. org}
}

@article{cho2022multivariate,
  title={Multivariate response regression with low-rank and generalized sparsity},
  author={Cho, Youngjin and Park, Seyoung},
  journal={Journal of the Korean Statistical Society},
  volume={51},
  number={3},
  pages={847--867},
  year={2022},
  publisher={Springer}
}

@article{zhu2022high,
  title={High-dimensional principal component analysis with heterogeneous missingness},
  author={Zhu, Ziwei and Wang, Tengyao and Samworth, Richard J},
  journal={Journal of the Royal Statistical Society Series B: Statistical Methodology},
  volume={84},
  number={5},
  pages={2000--2031},
  year={2022},
  publisher={Oxford University Press}
}

@article{anderson1951estimating,
  title={Estimating linear restrictions on regression coefficients for multivariate normal distributions},
  author={Anderson, Theodore Wilbur},
  journal={The Annals of Mathematical Statistics},
  volume={22},
  number={3},
  pages={327--351},
  year={1951},
  publisher={JSTOR}
}

@article{trendafilov2025overview,
  title={Overview of reduced-rank regression with dense and sparse coefficients, and a new estimation procedure},
  author={Trendafilov, N and Gallo, M and Simonacci, V and Todorov, V},
  journal={Behaviormetrika},
  volume={52},
  number={2},
  pages={593--625},
  year={2025},
  publisher={Springer}
}

@inproceedings{nie2012low,
  title={Low-rank matrix recovery via efficient schatten p-norm minimization},
  author={Nie, Feiping and Huang, Heng and Ding, Chris},
  booktitle={Proceedings of the AAAI Conference on Artificial Intelligence},
  volume={26},
  pages={655--661},
  year={2012}
}

@article{wang2025regularized,
  title={Regularized adaptive Huber matrix regression and distributed learning},
  author={Wang, Yue and Lu, Wenqi and Wang, Lei and Zhu, Zhongyi and Lin, Hongmei and Lian, Heng},
  journal={Statistica Sinica},
  volume={35},
  number={2},
  pages={919--937},
  year={2025}
}

@article{guo2018low,
  title={Low-rank matrix recovery via robust outlier estimation},
  author={Guo, Xiaojie and Lin, Zhouchen},
  journal={IEEE Transactions on Image Processing},
  volume={27},
  number={11},
  pages={5316--5327},
  year={2018},
  publisher={IEEE}
}

@article{chen2022robust,
  title={Robust reduced rank regression in a distributed setting},
  author={Chen, Xi and Liu, Weidong and Mao, Xiaojun},
  journal={Science China Mathematics},
  volume={65},
  number={8},
  pages={1707--1730},
  year={2022},
  publisher={Springer}
}

@inproceedings{wang2017efficient,
  title={Efficient distributed learning with sparsity},
  author={Wang, Jialei and Kolar, Mladen and Srebro, Nathan and Zhang, Tong},
  booktitle={International conference on machine learning},
  pages={3636--3645},
  year={2017},
  organization={PMLR}
}

@article{lee2017communication,
  title={Communication-efficient sparse regression},
  author={Lee, Jason D and Liu, Qiang and Sun, Yuekai and Taylor, Jonathan E},
  journal={Journal of Machine Learning Research},
  volume={18},
  number={5},
  pages={1--30},
  year={2017}
}

@article{luo2022distributed,
  title={Distributed adaptive Huber regression},
  author={Luo, Jiyu and Sun, Qiang and Zhou, Wen-Xin},
  journal={Computational Statistics \& Data Analysis},
  volume={169},
  pages={107419},
  year={2022},
  publisher={Elsevier}
}

@article{ma2025sparse,
  title   = {Sparse and Debiased Adaptive Huber Regression in Distributed Data:
             Aggregated and Communication-Efficient Approaches},
  author  = {Ma, Wei and Gao, Junzhuo and Wang, Lei and Lian, Heng},
  journal = {Statistica Sinica},
  volume  = {35},
  number  = {4},
  pages   = {1971--1990},
  year    = {2025}
}

@article{chen2017distributed,
  title={Distributed statistical machine learning in adversarial settings: Byzantine gradient descent},
  author={Chen, Yudong and Su, Lili and Xu, Jiaming},
  journal={Proceedings of the ACM on Measurement and Analysis of Computing Systems},
  volume={1},
  number={2},
  pages={1--25},
  year={2017},
  publisher={ACM New York, NY, USA}
}

@inproceedings{yin2018byzantine,
  title={Byzantine-robust distributed learning: Towards optimal statistical rates},
  author={Yin, Dong and Chen, Yudong and Kannan, Ramchandran and Bartlett, Peter},
  booktitle={International conference on machine learning},
  pages={5650--5659},
  year={2018},
  organization={PMLR}
}

@article{tu2023byzantine,
  title={Byzantine-robust distributed sparse learning for M-estimation},
  author={Tu, Jiyuan and Liu, Weidong and Mao, Xiaojun},
  journal={Machine Learning},
  volume={112},
  number={10},
  pages={3773--3804},
  year={2023},
  publisher={Springer}
}

@article{huber1973robust,
  title={Robust regression: asymptotics, conjectures and Monte Carlo},
  author={Huber, Peter J},
  journal={The Annals of Statistics},
  pages={799--821},
  volume={1}, number={5},
  year={1973},
  publisher={JSTOR}
}

@article{tan2023sparse,
  title={Sparse reduced rank Huber regression in high dimensions},
  author={Tan, Kean Ming and Sun, Qiang and Witten, Daniela},
  journal={Journal of the American Statistical Association},
  volume={118},
  number={544},
  pages={2383--2393},
  year={2023},
  publisher={Taylor \& Francis}
}

@misc{sasai2020adversarial,
  title         = {Adversarial Robust Low Rank Matrix Estimation: Compressed Sensing and Matrix Completion},
  author        = {Sasai, Takeyuki and Fujisawa, Hironori},
  year          = {2020},
  eprint        = {2010.13018},
  archivePrefix = {arXiv}
}

@misc{thompson2020outlier,
  title         = {Outlier-Robust Sparse/Low-Rank Least-Squares Regression and Robust Matrix Completion},
  author        = {Thompson, Philip},
  year          = {2020},
  eprint        = {2012.06750},
  archivePrefix = {arXiv}
}

@article{donoho2016high,
  title={High dimensional robust m-estimation: Asymptotic variance via approximate message passing},
  author={Donoho, David and Montanari, Andrea},
  journal={Probability Theory and Related Fields},
  volume={166},
  number={3},
  pages={935--969},
  year={2016},
  publisher={Springer}
}

@article{fan2019generalized,
  title={Generalized high-dimensional trace regression via nuclear norm regularization},
  author={Fan, Jianqing and Gong, Wenyan and Zhu, Ziwei},
  journal={Journal of Econometrics},
  volume={212},
  number={1},
  pages={177--202},
  year={2019},
  publisher={Elsevier}
}

@article{lu2019tensor,
  title={Tensor robust principal component analysis with a new tensor nuclear norm},
  author={Lu, Canyi and Feng, Jiashi and Chen, Yudong and Liu, Wei and Lin, Zhouchen and Yan, Shuicheng},
  journal={IEEE Transactions on Pattern Analysis and Machine Intelligence},
  volume={42},
  number={4},
  pages={925--938},
  year={2019},
  publisher={IEEE}
}

@article{nguyen2019localization,
  title={Localization of IoT networks via low-rank matrix completion},
  author={Nguyen, Luong Trung and Kim, Junhan and Kim, Sangtae and Shim, Byonghyo},
  journal={IEEE Transactions on Communications},
  volume={67},
  number={8},
  pages={5833--5847},
  year={2019},
  publisher={IEEE}
}

@article{liu2003robust,
  title={Robust singular value decomposition analysis of microarray data},
  author={Liu, Li and Hawkins, Douglas M and Ghosh, Sujoy and Young, S Stanley},
  journal={Proceedings of the National Academy of Sciences},
  volume={100},
  number={23},
  pages={13167--13172},
  year={2003},
  publisher={National Academy of Sciences}
}

@incollection{huber2011robust,
  title={Robust statistics},
  author={Huber, Peter J},
  booktitle={International encyclopedia of statistical science},
  pages={1248--1251},
  year={2011},
  publisher={Springer}
}

@article{wang2021cumulative,
  title={On cumulative slicing estimation for high dimensional data},
  author={Wang, Cheng and Yu, Zhou and Zhu, Liping},
  journal={Statistica Sinica},
  volume={31},
  number={1},
  pages={223--242},
  year={2021},
  publisher={JSTOR}
}

@inproceedings{lopezvalcarce2016distributed,
  title={Distributed multivariate regression with unknown noise covariance in the presence of outliers: An MDL approach},
  author={L{\'o}pez-Valcarce, Roberto and Romero, Daniel and Sala, Josep and Pages-Zamora, Alba},
  booktitle={2016 IEEE Statistical Signal Processing Workshop (SSP)},
  pages={1--5},
  year={2016},
  organization={IEEE}
}

@article{jiang2024novel,
  title={A novel robust multivariate Laplace distribution-based distributed consensus information fusion},
  author={Jiang, Zihao and Zhou, Weidong and Guo, Yu and Zhang, Chao and Tian, Lu},
  journal={Measurement},
  volume={225},
  pages={113986},
  year={2024},
  publisher={Elsevier}
}

@inproceedings{le2025federated,
  title={Federated Koopman-Reservoir Learning for Large-Scale Multivariate Time-Series Anomaly Detection},
  author={Le, Longtan and Nguyen, Tung-Anh and Shu, Han and Seneviratne, Suranga and Seon Hong, Choong and Tran, Nguyen H},
  booktitle={Proceedings of the 2025 SIAM International Conference on Data Mining (SDM)},
  pages={61--70},
  year={2025},
  organization={SIAM}
}

@article{kairouz2021advances,
  title={Advances and open problems in federated learning},
  author={Kairouz, Peter and McMahan, H Brendan},
  journal={Foundations and Trends in Machine Learning},
  volume={14},
  number={1-2},
  pages={1--210},
  year={2021},
  publisher={Emerald Publishing Limited}
}

@article{hubert2019mac,
  title={MacroPCA: An all-in-one PCA method allowing for missing values as well as cellwise and rowwise outliers},
  author={Hubert, Mia and Rousseeuw, Peter J and Van den Bossche, Wannes},
  journal={Technometrics},
  volume={61},
  number={4},
  pages={459--473},
  year={2019},
  publisher={Taylor \& Francis}
}

@inproceedings{bhaskara2018low,
  title     = {Low Rank Approximation in the Presence of Outliers},
  author    = {Bhaskara, Aditya and Kumar, Srivatsan},
  booktitle = {Approximation, Randomization, and Combinatorial Optimization.
               Algorithms and Techniques (APPROX/RANDOM 2018)},
  series    = {Leibniz International Proceedings in Informatics},
  volume    = {116},
  pages     = {4:1--4:16},
  year      = {2018},
}

@article{bunea2011optimal,
  title={Optimal selection of reduced rank estimators of high-dimensional matrices},
  author={Bunea, Florentina and She, Yiyuan and Wegkamp, Marten H},
  journal={The Annals of Statistics},
  volume={39},
  number={2},
  pages={1282--1309},
  year={2011},
  publisher={Institute of Mathematical Statistics}
}

@article{wickham2011asa,
  title   = {{ASA} 2009 Data Expo},
  author  = {Wickham, Hadley},
  journal = {Journal of Computational and Graphical Statistics},
  volume  = {20},
  number  = {2},
  pages   = {281--283},
  year    = {2011},
  publisher={Taylor \& Francis}
}

@article{wang2013calibrating,
  title={Calibrating non-convex penalized regression in ultra-high dimension},
  author={Wang, Lan and Kim, Yongdai and Li, Runze},
  journal={Annals of statistics},
  volume={41},
  number={5},
  pages={2505},
  year={2013}
}

@article{zhang2017cautionary,
  title={Cautionary tales on air-quality improvement in Beijing},
  author={Zhang, Shuyi and Guo, Bin and Dong, Anlan and He, Jing and Xu, Ziping and Chen, Song Xi},
  journal={Proceedings of the Royal Society A: Mathematical, Physical and Engineering Sciences},
  volume={473},
  number={2205},
  pages={20170457},
  year={2017},
  publisher={The Royal Society Publishing London}
}

@article{dehouche2020dataset,
  title={Dataset on usage and engagement patterns for Facebook Live sellers in Thailand},
  author={Dehouche, Nassim},
  journal={Data in Brief},
  volume={30},
  pages={105661},
  year={2020},
  publisher={Elsevier}
}

@article{moro2016predicting,
  title={Predicting social media performance metrics and evaluation of the impact on brand building: A data mining approach},
  author={Moro, S{\'e}rgio and Rita, Paulo and Vala, Bernardo},
  journal={Journal of Business Research},
  volume={69},
  number={9},
  pages={3341--3351},
  year={2016},
  publisher={Elsevier}
}

\clearpage

\appendix
\renewcommand{\thetable}{\thesection.\arabic{table}}
\renewcommand{\thefigure}{\thesection.\arabic{figure}}
\renewcommand{\thetheorem}{\thesection.\arabic{theorem}}
\renewcommand{\theequation}{\thesection.\arabic{equation}}

\makeatletter
\@addtoreset{table}{section}
\@addtoreset{figure}{section}
\@addtoreset{theorem}{section}
\@addtoreset{equation}{section}
\makeatother
\section{Distributed Optimization Algorithm for D4R}\label{sec:D4R_alg}
\begin{algorithm}[ht]
\caption{Distributed Optimization Procedure for D4R}
\label{alg:dist_robust}
\begin{algorithmic}[1]
\raggedright
\REQUIRE Local data $\{(\bs X_{\mathcal{I}_k\cdot}, \bs Y_{\mathcal{I}_k\cdot})\}_{k=1}^m$, target rank $r$, total rounds $T$, $\bs B^{(0)} = \bs 0_{p \times q}$, and $\{\lambda_k^{(t)}\}_{k\in[m], t=0,\ldots,T-1}$.
\FOR{$t = 1, 2, \dots, T$}
    \STATE The central machine broadcasts the current $\bs B^{(t-1)}$ to all machines.

    \STATE Each machine $k$ updates its contamination matrix via
    \begin{align*}
        \bs C_{\mathcal{I}_k\cdot}^{(t-1)} = \mathcal{H}_{\lambda_k^{(t-1)}}\left(\frac{\bs Y_{\mathcal{I}_k \cdot} - \bs X_{\mathcal{I}_k \cdot} \bs B^{(t-1)}}{\sqrt{N}}\right).
    \end{align*}
    \STATE Each machine $k$ computes the adjusted local gradient and sends this $p \times q$ matrix to the central machine
    \begin{align*}
        \bs G_k^{(t-1)} = \bs X_{\mathcal{I}_k\cdot}^\top ( \bs Y_{\mathcal{I}_k \cdot} - \bs X_{\mathcal{I}_k \cdot} \bs B^{(t-1)} - \sqrt{N} \bs C_{\mathcal{I}_k\cdot}^{(t-1)} ).
    \end{align*}

    \STATE The central machine collects adjusted gradients from all $m$ machines and constructs the pseudo-response matrix
    \begin{align*}
        \bs M_{\bs B}^{(t-1)} = \bs X_{\mathcal{I}_1\cdot} \bs B^{(t-1)} + \bs X_{\mathcal{I}_1\cdot} \hat{\bs \Sigma}_1^{-1} \frac{1}{N} \sum_{k=1}^m \bs G_k^{(t-1)}.
    \end{align*}
    \STATE The central machine updates $\bs B^{(t)}$ via
    \begin{align*}
        \bs B^{(t)}=\frac{1}{n}\hat{\boldsymbol{\Sigma}}_1^{-1}\bs X_{\mathcal{I}_1\cdot}^\top \bs M_{\bs B}^{(t-1)} P_{V(\bs X_{\mathcal{I}_1 \cdot}, \bs M_{\bs B}^{(t-1)},r)}.
    \end{align*}

\ENDFOR
\STATE \textbf{Output:} $\hat{\bs B} = \bs B^{(T)}$, $\hat{\bs C} = (\bs C_{\mathcal{I}_1\cdot}^{(T-1)\top}, \ldots, \bs C_{\mathcal{I}_m\cdot}^{(T-1)\top} )^\top$.
\end{algorithmic}
\end{algorithm}
\section{Proofs of Main Results}\label{app:proofs}

The proof of our main results follows the iterative process detailed in Algorithm 1. Throughout this appendix, we denote the symmetric difference of sets $A_1$ and $A_2$ as $A_1 \triangle A_2 = (A_1 \setminus A_2) \cup (A_2 \setminus A_1)$. Let $\mathcal{O}_k^*=\{i\in \mathcal{I}_k:\bs C^*_{i\cdot} \ne \bs 0 \}$ denote the index set of contaminated observations on machine $k$ and define the global contamination set as $\mathcal{O}^* = \bigcup_{k=1}^m\mathcal{O}_k^*$. Furthermore, to track the convergence at each iteration $t$, we define the estimation errors in the Frobenius norm as $e_{\bs B}^{(t)} := \|\bs B^* - \bs B^{(t)}\|_F$ and $e_{\bs C}^{(t)} := \|\bs C^* - \bs C^{(t)}\|_F$. To facilitate our theoretical analysis, particularly for the hard thresholding step, we introduce a complementary truncation operator $\mathcal{T}_\lambda : \mathbb{R}^{v \times q} \to \mathbb{R}^{v \times q}$:
$$\left(\mathcal{T}_\lambda(\bs A)\right)_{i\cdot} := \bs A_{i\cdot} \times \mathbf{1} \left( \|\bs A_{i\cdot}\|_2 < \lambda \right), \quad \text{for } i \in [v].$$
This operator captures the components filtered out by the threshold. By definition, it trivially follows that $\mathcal{H}_\lambda(\bs A) = \bs A - \mathcal{T}_\lambda(\bs A)$.

\subsection{Step 1: Local contamination learning in each machine}
In the first round, each machine $k$ calculates the outlier estimator as
\begin{equation}
    \begin{split}
        \bs C_{\mathcal{I}_k\cdot}^{(0)}&=H_{\lambda_k^{(0)}}(\frac{\bs Y_{\mathcal{I}_k \cdot} - \bs X_{\mathcal{I}_k \cdot} \bs B^{(0)}}{\sqrt{N}})\\
        &=H_{\lambda_k^{(0)}}(\bs C^*_{\mathcal{I}_k\cdot} + \frac{1}{\sqrt{N}}\bs X_{\mathcal{I}_k} (\bs B^* - \bs B^{(0)}) + \frac{1}{\sqrt{N}} \bs{\mathcal{E}}_{\mathcal{I}_k\cdot})\\
        & = \bs C^*_{\mathcal{I}_k\cdot} + \frac{1}{\sqrt{N}}\bs X_{\mathcal{I}_k} (\bs B^* - \bs B^{(0)}) + \frac{1}{\sqrt{N}} \bs{\mathcal{E}}_{\mathcal{I}_k\cdot} \\
        &- \mathcal{T}_{\lambda_k^{(0)}}(\bs C^*_{\mathcal{I}_k\cdot} + \frac{1}{\sqrt{N}}\bs X_{\mathcal{I}_k} (\bs B^* - \bs B^{(0)}) + \frac{1}{\sqrt{N}} \bs{\mathcal{E}}_{\mathcal{I}_k\cdot})
    \end{split}
\end{equation}

We first establish the row-sparsity and the estimation error rate of $C_{\mathcal{I}_k\cdot}^{(0)}$. Let $\mathcal{O}_k^{(t)}$ denote the index set of detected outliers at the $k$-th machine in the $t$-th round, meaning that $\mathcal{O}_k^{(0)}=\{ i\in \mathcal{I}_k: \bs C_{i\cdot}^{(0)} \ne \bs 0\}$.

The row-subset bounds hold on an event determined by $(\bs X,\bs{\mathcal E})$. For each $J\subseteq[N]$ of size $s\ge1$, use tail parameter $3s\log N$ in the covariance bound from the proof of Lemma~\ref{lemma:local_spectral_norm}. A union bound over at most $N^s$ subsets of each size gives $\|\bs X_{J\cdot}\|_2\lesssim\sqrt{p+|J|\log N}$ for all $J$, with failure probability $\mathcal O(N^{-2})$. This includes the global subsets in Lemma~\ref{lemma:global_spectral_norm}. The maximum noise row norm in Lemma~\ref{lemma:partial_noise} also controls the noise on every subset at once. In the error bound below, the threshold bounds the scaled residual on each missed contaminated row. Thus the contaminated rows and their shifts may be chosen after observing the clean sample, with the sample-size and threshold conditions of Theorem~\ref{thm:round_U_error} evaluated at the realized counts.

Now, we prove $|\mathcal{O}_k^{(0)} \setminus \mathcal{O}_k^* | < C_s o_k$ by contradiction, where $C_s \ge 1$ is a constant. Specifically, if $|\mathcal{O}_k^{(0)} \setminus \mathcal{O}_k^* | \ge C_s o_k$, we can always find a subset $\mathcal{O}'_k \subseteq (\mathcal{O}_k^{(0)} \setminus \mathcal{O}_k^*) \subset \mathcal{I}_k$ satisfying $|\mathcal{O}'_k| = C_s o_k$. Then, with Lemmas \ref{lemma:local_spectral_norm} and \ref{lemma:partial_noise}, there exist universal positive constants $C',c$ such that
\begin{equation}
\begin{split}
    \sqrt{C_s o_k} \lambda_k^{(0)} &\le \sqrt{\sum_{i \in \mathcal{O}'_k} \| (\bs C^{(0)})_{i\cdot} \|_2^2} = \| \bs C^{(0)}_{\mathcal{O}'_k\cdot} \|_F\\
    &< \frac{1}{\sqrt{N}} \| \bs X_{\mathcal{O}'_k\cdot}\|_2 \|\bs B^* - \bs B^{(0)}\|_F + \frac{1}{\sqrt{N}}\|\bs{\mathcal{E}}_{\mathcal{O}'_k\cdot}\|_F\\
    & \le C_{X,2} \sqrt{C_s}\sqrt{\frac{p+o_k \log N}{N}} \|\bs B^* - \bs B^{(0)}\|_F + C' \sigma \sqrt{C_s} \frac{\sqrt{q o_k} + \sqrt{o_k \log N}}{\sqrt{N}}
\end{split}
\end{equation}
holds with probability at least $1 -\mathcal{O}(e^{-c \log N})$, where the constant $C_{X,2}$ follows from \eqref{eq:local_spectral_norm} in Lemma \ref{lemma:local_spectral_norm}.

Therefore, by taking
\begin{equation}
    \lambda_k^{(0)}=C_{X,2}\sqrt{\frac{p+ o_k\log N}{o_k N}} e_{\bs B}^{(0)} +C' \sigma \frac{\sqrt{q}+\sqrt{\log N}}{\sqrt{N}},
\end{equation}
for every $k \in [m]$, we show the contradiction and thus $|\mathcal{O}_k^{(0)} \setminus \mathcal{O}_k^* | < C_s o_k$. Then, for all $k \in [m]$, with probability at least $1 - \mathcal{O}(e^{-c \log N})$, we have
\begin{equation}
    \begin{split}
    &\| \bs C_{\mathcal{I}_k\cdot}^{(0)} - \bs C_{\mathcal{I}_k\cdot}^*\|_F \\
    \le& \sqrt{\sum_{i \in \mathcal{O}_k^{(0)} \cup \mathcal{O}_k^*} \left\| \left(\frac{1}{\sqrt{N}}\bs X_{\mathcal{I}_k} (\bs B^* - \bs B^{(0)}) + \frac{1}{\sqrt{N}} \bs{\mathcal{E}}_{\mathcal{I}_k\cdot}\right)_{i\cdot} \right\|_2^2} \\
    &\quad + \sqrt{\sum_{i \in \mathcal{O}_k^*} \left\| \left(\frac{\bs Y_{\mathcal{I}_k\cdot} - \bs X_{\mathcal{I}_k\cdot}\bs B^{(0)}}{\sqrt{N}}\right)_{i\cdot} \right\|_2^2 \mathbf{1}\left( \left\| \left(\frac{\bs Y_{\mathcal{I}_k\cdot} - \bs X_{\mathcal{I}_k\cdot}\bs B^{(0)}}{\sqrt{N}}\right)_{i\cdot} \right\|_2 < \lambda_k^{(0)} \right)} \\
    \le &2\sqrt{C_s} C_{X,2} \sqrt{\frac{p + o_k \log N}{N}} \|\bs B^* - \bs B^{(0)}\|_F + 2 C' \sigma \sqrt{C_s} \frac{\sqrt{q o_k} + \sqrt{o_k \log N}}{\sqrt{N}} + \sqrt{o_k} \lambda_k^{(0)} \\
    \le &\underbrace{C_{X,2}(2\sqrt{C_s} + 1)}_{=: C_1} \sqrt{\frac{p + o_k \log N}{N}} e_{\bs B}^{(0)} + \underbrace{C'(2\sqrt{C_s} + 1)}_{=: C_2} \sigma \frac{\sqrt{q o_k} + \sqrt{o_k \log N}}{\sqrt{N}},
    \end{split}
\end{equation}
Summing over machines gives
\begin{equation}
    \begin{split}
        e_{\bs C}^{(0)} &= \|\bs C^{(0)} - \bs C^*\|_F = \sqrt{\sum_{k \in [m]} \|\bs C_{\mathcal{I}_k\cdot}^{(0)} - \bs C_{\mathcal{I}_k\cdot}^*\|_F^2} \\
    &\le \sqrt{ 2 C_1^2 (e_{\bs B}^{(0)})^2 \sum_{k \in [m]} \frac{p + o_k \log N}{N} + 4 C_2^2 \sigma^2 \sum_{k \in [m]} \frac{q o_k + o_k \log N}{N} } \\
    &\le \sqrt{2} C_1 \sqrt{\frac{p}{n} + \frac{O \log N}{N}} e_B^{(0)} + 2 C_2 \sigma \sqrt{\frac{q O + O \log N}{N}},
    \end{split}
\end{equation}
holds with probability at least $1 - \mathcal{O}(e^{-c \log N})$, and $|\mathcal{O}^{(0)} \triangle \mathcal{O}^*| < (C_s + 1)O$.

The same argument applies at every round $t\ge1$. By taking
\begin{equation}
    \lambda_k^{(t)}=C_{X,2}\sqrt{\frac{p+ o_k\log N}{o_k N}} e_{\bs B}^{(t)} +C' \sigma \frac{\sqrt{q}+\sqrt{\log N}}{\sqrt{N}},
\end{equation}
the estimation error bound for the outlier matrix naturally extends to any $t$-th communication round ($t > 0$). Specifically, we have
\begin{equation}
    e_{\bs C}^{(t)} \le \sqrt{2} C_1 \sqrt{\frac{p}{n} + \frac{O \log N}{N}} e_{\bs B}^{(t)} + 2 C_2 \sigma \sqrt{\frac{q O + O \log N}{N}}
\end{equation}
which holds with probability at least $1 - \mathcal{O}(e^{-c \log N})$, alongside $|\mathcal{O}^{(t)} \triangle \mathcal{O}^*| < (C_s + 1)O$. The proof is omitted as it closely follows the initial round. We emphasize that this result holds not only in the case $o_k > 0$, but also in the case $o_k = 0$. In such an uncontaminated scenario, simply setting $\lambda_k^{(t)} := C_{X,2}\sqrt{\frac{p+\log N}{N}} e_{\bs B}^{(t)} + C''' \sigma \frac{\sqrt{q}+\sqrt{\log N}}{\sqrt{N}}$ theoretically guarantees that the detected outlier set is empty, i.e., $\mathcal{O}_k^{(t)} = \emptyset$.

\subsection{Step 2: Low-rank learning in the central machine}

Let $\bs M_{e}^{(t-1)}= \bs M_{\bs B}^{(t-1)} - \bs X_{\mathcal{I}_1 \cdot}\bs B^*$. By the optimality condition $Q(\bs B^{(t)};\bs B^{(t-1)})\le Q(\bs B^*;\bs B^{(t-1)})$, we have
\begin{equation}\label{eq:opt}
    \frac{1}{2} \| \bs X_{\mathcal{I}_1 \cdot} \bs B^{(t)} - \bs X_{\mathcal{I}_1 \cdot} \bs B^*\|_F^2 \le \langle \bs M_{\bs B}^{(t-1)} - \bs X_{\mathcal{I}_1 \cdot}\bs B^*, \bs X_{\mathcal{I}_1 \cdot} \bs B^{(t)} - \bs X_{\mathcal{I}_1 \cdot} \bs B^*\rangle.
\end{equation}

Notice that the first term in the inner product can be decomposed as
\begin{equation}
\begin{split}
    &\bs M_{\bs B}^{(t-1)} - \bs X_{\mathcal{I}_1 \cdot}\bs B^*\\
    =&\bs X_{\mathcal{I}_1\cdot} \bs B^{(t-1)}+ \bs X_{\mathcal{I}_1\cdot} \hat{\bs \Sigma}_1^{-1}[\frac{1}{N} \bs X^\top (\bs Y - \bs X \bs B^{(t-1)}-\sqrt{N} \bs C^{(t-1)})] - \bs X_{\mathcal{I}_1 \cdot}\bs B^*\\
     = & \bs X_{\mathcal{I}_1 \cdot} \hat{\bs \Sigma}_1^{-1}\{ \frac{1}{N} \bs X^\top \bs{\mathcal{E}} + (\hat{\bs \Sigma}_1 - \hat{\bs \Sigma})({\bs B}^{(t-1)}- \bs B^*) \} + \bs X_{\mathcal{I}_1 \cdot} \hat{\bs \Sigma}_1^{-1} \frac{1}{\sqrt{N}} \bs X^\top (\bs C^* - {\bs C}^{(t-1)}).
\end{split}
\end{equation}
Substituting this decomposition into \eqref{eq:opt}, and applying the von Neumann’s trace duality inequality to the first term along with the Cauchy-Schwarz inequality to the second term, we obtain
\begin{equation}
    \begin{split}
        &\frac{1}{2} \| \bs X_{\mathcal{I}_1 \cdot} \bs B^{(t)} - \bs X_{\mathcal{I}_1 \cdot} \bs B^*\|_F^2 \\
        \le & \| \frac{1}{N} \bs X_{\mathcal{I}_1 \cdot} \hat{\bs \Sigma}_1^{-1} \bs X^\top \bs{\mathcal{E}}\|_2 \| \bs X_{\mathcal{I}_1 \cdot} \bs B^{(t)} - \bs X_{\mathcal{I}_1 \cdot} \bs B^*\|_*\\
        &+ \| \bs X_{\mathcal{I}_1 \cdot} \hat{\bs \Sigma}_1^{-1} (\hat{\bs \Sigma}_1 - \hat{\bs \Sigma})({\bs B}^{(t-1)}- \bs B^*) \|_F \| \bs X_{\mathcal{I}_1 \cdot} \bs B^{(t)} - \bs X_{\mathcal{I}_1 \cdot} \bs B^*\|_F\\
        & +  \|\bs X_{\mathcal{I}_1 \cdot} \hat{\bs \Sigma}_1^{-1} \frac{1}{\sqrt{N}} \bs X^\top (\bs C^* - {\bs C}^{(t-1)})\|_F \|\bs X_{\mathcal{I}_1 \cdot} \bs B^{(t)} - \bs X_{\mathcal{I}_1 \cdot} \bs B^*\|_F.
    \end{split}
\end{equation}

It remains to deal with $I_1:=\| \frac{1}{N} \bs X_{\mathcal{I}_1 \cdot} \hat{\bs \Sigma}_1^{-1} \bs X^\top \bs{\mathcal{E}}\|_2$, $I_2:=\| \bs X_{\mathcal{I}_1 \cdot} \hat{\bs \Sigma}_1^{-1} (\hat{\bs \Sigma}_1 - \hat{\bs \Sigma})({\bs B}^{(t-1)}- \bs B^*) \|_F$ and $I_3:=\|\bs X_{\mathcal{I}_1 \cdot} \hat{\bs \Sigma}_1^{-1} \frac{1}{\sqrt{N}} \bs X^\top (\bs C^* - {\bs C}^{(t-1)})\|_F$.

By submultiplicativity of the spectral norm and Lemmas~\ref{lemma:spectral_norm_X1}, \ref{lemma:inverse_spectral_norm}, and \ref{lemma:Xnoise_bound}, we have
\begin{equation}
\begin{split}
    I_1 \le& \| \bs X_{\mathcal{I}_1 \cdot} \hat{\bs \Sigma}_1^{-1}(\frac{1}{N} \bs X^\top \bs{\mathcal{E}})\|_2 \\
    \le &\| \bs X_{\mathcal{I}_1 \cdot} \|_2 \|\hat{\bs \Sigma}_1^{-1}\|_2 \|\frac{1}{N} \bs X^\top \bs{\mathcal{E}}\|_2  \\
    \le& C_{X,3} (\sqrt{n}+\sqrt{p}+\sqrt{\log n}) \frac{2}{C_L} C_3 \sigma \sqrt{\frac{p+q +\log(2/\epsilon)}{N}},
\end{split}
\end{equation}
This bound holds with probability at least $1-\epsilon-\mathcal{O}(e^{-c\log n})-c_1e^{-c_2N}$. Since $N\ge n$, the last term is absorbed into $\mathcal{O}(e^{-c\log n})$ after adjusting constants, yielding the stated probability bound.

For the covariance discrepancy term, Lemma~\ref{lemma:cov_difference} gives
\begin{equation}
\begin{split}
    I_2 \le&  \|\bs X_{\mathcal{I}_1 \cdot} \hat{\bs \Sigma}_1^{-1} (\hat{\bs \Sigma}_1 - \hat{\bs \Sigma})({\bs B}^{(t-1)}- \bs B^*) \|_F\\
    \le & \|\bs X_{\mathcal{I}_1 \cdot} \|_2 \|\hat{\bs \Sigma}_1^{-1}\|_2 \|\hat{\bs \Sigma}_1 - \hat{\bs \Sigma}\|_2 \|{\bs B}^{(t-1)}- \bs B^* \|_F \\
    \le&  C_{X,3} (\sqrt{n}+\sqrt{p}+\sqrt{\log n}) \frac{2}{C_L} C_{X,1}\left(\sqrt{\frac{p+\log n}{n}} + \sqrt{\frac{p+\log n}{N}}\right)e_{\bs B}^{(t-1)},
\end{split}
\end{equation}
which holds with probability at least $1  - \mathcal{O}(e^{-c \log n})$.

For $I_3$, let $\mathcal{O}_\mathrm{full}$ be the index set of the non-zero rows in $(\boldsymbol{C}^* - {\boldsymbol{C}}^{(t-1)})$ with cardinality $|\mathcal{O}_\mathrm{full}| \le (C_s+1) O$. We apply Lemma \ref{lemma:global_spectral_norm} to bound $\|\boldsymbol{X}_{\mathcal{O}_\mathrm{full}\cdot}\|_2$, which yields
\begin{equation}
\begin{split}
    I_3\le &\|\bs X_{\mathcal{I}_1 \cdot}\|_2 \|\hat{\bs \Sigma}_1^{-1}\|_2 \frac{1}{\sqrt{N}} \|\bs X_{\mathcal{O}_\mathrm{full}\cdot} \|_2 \| (\bs C^* - {\bs C}^{(t-1)})\|_F \\
    \le & C_{X,3} (\sqrt{n}+\sqrt{p}+\sqrt{\log n}) \frac{2}{C_L} \sqrt{C_s+1}C_{X,2} \sqrt{\frac{p+O\log N}{N}} e_{\bs C}^{(t-1)}\\
    \le & C_{X,3} (\sqrt{n}+\sqrt{p}+\sqrt{\log n}) \frac{2}{C_L} \sqrt{C_s+1}C_{X,2} \sqrt{\frac{p+O\log N}{N}}\\
    &\times \{  \sqrt{2} C_1 \sqrt{\frac{p}{n} + \frac{O \log N}{N}} e_{\bs B}^{(t-1)} + 2 C_2 \sigma \sqrt{\frac{q O + O \log N}{N}}\},
\end{split}
\end{equation}
which holds with probability at least $1 - \mathcal{O}(e^{-c \log n})$.

By Cauchy–Schwarz inequality, we have
\begin{equation}
    \| \bs X_{\mathcal{I}_1 \cdot} \bs B^{(t)} - \bs X_{\mathcal{I}_1 \cdot} \bs B^*\|_* \le \sqrt{2r}\| \bs X_{\mathcal{I}_1 \cdot} \bs B^{(t)} - \bs X_{\mathcal{I}_1 \cdot} \bs B^*\|_F.
\end{equation}

Note that $ \| \bs X_{\mathcal{I}_1 \cdot} \bs B^{(t)} - \bs X_{\mathcal{I}_1 \cdot} \bs B^*\|_F^2 \ge n \Lambda_{\min}(\hat{\bs \Sigma}_1)\| \bs B^{(t)} - \bs B^*\|_F^2 \ge n \frac{C_L}{2} \| \bs B^{(t)} - \bs B^*\|_F^2$ holds with probability at least $1 - \mathcal{O}(e^{-c \log n})$, we have
\begin{equation}
    e_{\bs B}^{(t)}=\| \bs B^{(t)} - \bs B^*\|_F \le \sqrt{\frac{2}{n C_L}}\| \bs X_{\mathcal{I}_1 \cdot} \bs B^{(t)} - \bs X_{\mathcal{I}_1 \cdot} \bs B^*\|_F.
\end{equation}

Combining the preceding bounds gives
\begin{equation}\label{eq:recurrence_decoupled}
    e_{\bs B}^{(t)} \le \kappa \cdot e_{\bs B}^{(t-1)} + \Delta,
\end{equation}
where
\begin{equation}\label{eq:kappa_explicit}
    \kappa = 3 \{ \frac{8\sqrt{2} C_{X,3} C_{X,1} + 16 \sqrt{C_s+1} C_{X,3} C_{X,2} C_1}{C_L^{3/2}}(\sqrt{\frac{p+\log n}{n}}+\frac{O \log N}{N}) \}
\end{equation}
and
\begin{equation}\label{eq:delta_explicit}
\begin{split}
    \Delta = 3 \sigma \Bigg\{ & \left( \frac{8 C_{X,3} C_3}{C_L^{3/2}} + \frac{4\sqrt{2 C_s+2} C_{X,3} C_{X,2} C_2}{C_L^{3/2}} \right) \sqrt{\frac{r(p+q+\log(2/\epsilon))}{N}} \\
    & + \frac{12\sqrt{2 C_s+2} C_{X,3} C_{X,2} C_2}{C_L^{3/2}} \frac{O(q+\log N)}{N} \Bigg\}.
\end{split}
\end{equation}

Let $C = 4 (1 \vee A^2)$ with $A := \frac{24\sqrt{2} C_{X,3} C_{X,1} + 48 \sqrt{C_s+1} C_{X,3} C_{X,2} C_1}{C_L^{3/2}}$ in Assumption 2. It is easy to verify that $\kappa \le 1/2$.

Unrolling the recurrence inequality \ref{eq:recurrence_decoupled} to the $T$-th iteration yields $e_{\bs B}^{(T)} \le \kappa^T e_{\bs B}^{(0)} + 2\Delta$. To ensure the optimization error is dominated by the statistical error, we require $\kappa^T e_{\bs B}^{(0)} \asymp \Delta$. Moreover, we have $\Delta \asymp  \sigma (\sqrt{\frac{r(p+q)}{N}} +\frac{qO + O \log N}{N})$. Consequently, assuming there exist constants $\alpha_1 > 0$ and $\alpha_2 \in (0,1)$ such that $e_{\bs B}^{(0)}/\sigma \le N^{\alpha_1}$ and $\max\{ m p, O  \} \le N^{\alpha_2}$, then the required number of communication rounds $T$ can be explicitly specified as
\begin{equation}
\begin{split}
    T &= \frac{\log( C'' \sigma / e_{\bs B}^{(0)}) - \log N+ \log(\sqrt{N r (p+q)} + O\log N+qO)}{\log(A / N) + \log \left( \sqrt{N m (p+\log n)} + O\log N  \right)} \\
    &\asymp \frac{\log( e_{\bs B}^{(0)} / \sigma) + \log N - \log(\sqrt{N r (p+q)} + O\log N+ qO )}{\log(N) - \log \left( \sqrt{N m (p+\log n)} + O\log N \right)} \\
    &\lesssim \frac{\left(1+\alpha_1 \right) \log N}{\log N - \frac{1+\alpha_2}{2} \log N - \log\log N-\log 3} \asymp 1.
\end{split}
\end{equation}

Since $T \asymp 1$, we conclude that the desired estimation error rate is achieved within a finite number of communication rounds, with probability at least $1 - \epsilon - \mathcal{O}(e^{-c \log n})$.

\subsection{Contamination support and rank recovery}
\label{app:support_rank_recovery}

For a row set $J$, write $\bs X_J$, $\bs Y_J$, and $\bs{\mathcal E}_J$ for the corresponding matrices restricted to $J$. Let $S_*$ be the set of contaminated rows and let $S_{*,k}=S_*\cap\mathcal I_k$ be its restriction to machine $k$. At the current iterate $\bs B$, machine $k$ forms $\bs R=\bs Y_{\mathcal I_k}-\bs X_{\mathcal I_k}\bs B$. A hard-thresholding candidate with support $S\subseteq\mathcal I_k$ sets the adjusted residual to zero on $S$, leaving $L(S)=\sum_{i\in\mathcal I_k\setminus S}\|\bs R_{i\cdot}\|_2^2$. Its hBIC score is $H(S)=\log L(S)+a|S|$, with $a=\gamma_{\bs C}q\log n/n$. The rule in Section~\ref{sec:exp:sim} admits candidates with $|S|\le s_{\max}$ and $L(S)>0$, and includes the empty support when $\bs R\ne\bs 0$.

For $\bs R\ne\bs 0$, let $\widehat S$ minimize $H$ over the admissible supports and set $\widehat L=L(\widehat S)$. For each admissible $S$, the difference $H(S)-H(\widehat S)$ is nonnegative and, by $\log x\le x-1$, at most $(L(S)-\widehat L)/\widehat L+a(|S|-|\widehat S|)$. Thus $\widehat S$ also minimizes $L(S)/N+\widehat\lambda_{\mathrm{imp}}^2|S|$ over the same supports, where $\widehat\lambda_{\mathrm{imp}}^2=a\widehat L/N$. Over all supports, the quadratic criterion gives a hard threshold at $\widehat\lambda_{\mathrm{imp}}$. If $\widehat L/(nq)\asymp\sigma^2$ and $\gamma_{\bs C}q^2\log n\asymp q+\log N$, this threshold is of order $\sigma(\sqrt q+\sqrt{\log N})/\sqrt N$, the noise term in Theorem~\ref{thm:round_U_error}.

Use the threshold scale $\tau_{k,t}=\sqrt{p/[N(o_k\vee1)]+\log N/N}\,U_t+\sigma(\sqrt q+\sqrt{\log N})/\sqrt N$, where $U_t$ bounds $e_{\bs B}^{(t)}$ on the concentration event for Theorem~\ref{thm:round_U_error}. Suppose the rank bound is at least $\operatorname{rank}(\bs B^*)$ and, on each machine and in each round, a threshold in $[c_-\tau_{k,t},c_+\tau_{k,t}]$ gives the hBIC support. A threshold with that support gives the same contamination update as hBIC. A sufficiently large $c_-$ controls false selections, and for fixed $c_+\ge c_-$ the missed-row contribution is at most $\sqrt{o_k}\,c_+\tau_{k,t}$. The one-round argument then gives $e_{\bs B}^{(t+1)}\le\kappa U_t+\Delta$, with $\kappa$ and $\Delta$ of the orders in \eqref{eq:kappa_explicit} and \eqref{eq:delta_explicit}. A sufficiently large sample-size constant gives $\kappa\le1/2$. Taking $U_t=\kappa^t e_{\bs B}^{(0)}+\Delta/(1-\kappa)$ yields the threshold schedule and finite-round error rate in Theorem~\ref{thm:round_U_error}.

To compare hBIC scores, suppose $|S_{*,k}|\le b\le s_{\max}$ and let $u$ bound the clean residual norms. When $b>0$, suppose the contaminated residual norms are at least $v>u$. A grid point in $(u/\sqrt N,v/\sqrt N]$ gives the true support $S_{*,k}$. Suppose also that $L(S_{*,k})\le L_+$ and that every threshold support $S\supseteq S_{*,k}$ within the row cap has $L(S)\ge L_->0$. Then $S_{*,k}$ is admissible and uniquely minimizes $H$ if
\begin{equation}\label{eq:hbic_support_margin}
    a>\frac{u^2}{L_-},
    \qquad
    \log\left(1+\frac{b v^2}{L_+}\right)>ab.
\end{equation}
When $b=0$, the empty support is available and only the first inequality is needed.

Residual separation makes every threshold support a subset or superset of $S_{*,k}$. Adding $j\ge1$ clean rows with total squared residual norm $D\le ju^2$ increases the score by $aj-\log(1+D/L(S))$. This is at least $j(a-u^2/L_-)>0$. Missing $j\ge1$ contaminated rows raises the RSS by at least $jv^2$, so the score increases by at least $\log(1+jv^2/L_+)-aj>0$. The latter inequality follows from \eqref{eq:hbic_support_margin} and concavity of the logarithm for $j\le b$.

For joint support and rank recovery, assume a balanced partition chosen independently of the data and i.i.d.\ $\mathcal N(0,\sigma^2)$ noise entries independent of $\bs X$, with $\sigma>0$. Let $\mathfrak S$ be a fixed, nonempty family of possible global supports, each with at most $b$ contaminated rows per machine, where $0\le b\le s_{\max}<n-p$. The bounds are uniform over $\mathfrak S$, so the support and response shifts can depend on the clean sample. For a fixed support, $|\mathfrak S|=1$.

Write $\bs H=\hat{\bs\Sigma}_1$ and $\bs\Sigma_J=\bs X_J^\top\bs X_J/N$. Let $\mathcal D$ be the design event on which
\begin{equation}\label{eq:joint_recovery_design}
\begin{gathered}
    h_-\bs I_p\preceq\bs H\preceq h_+\bs I_p,\qquad
    \|\bs X\|_2^2/N\le c_X,\qquad h_->0,\\
    \max_i\|\bs X_{i\cdot}\|_2\le \ell_X,\qquad
    \max_k\|\bs X_{\mathcal I_k}\|_2\le \ell_{\mathrm{loc}},\\
    \sup_{S\in\mathfrak S}
    \left\|\bs I_p-\bs H^{-1/2}\bs\Sigma_{S^c}\bs H^{-1/2}\right\|_2
    \le \kappa_0<\frac12
\end{gathered}
\end{equation}
for deterministic bounds $h_-,h_+,c_X,\ell_X,\ell_{\mathrm{loc}}$, and $\kappa_0\ge0$. Set $\varepsilon_X=\Pr(\mathcal D^c)$. For $0<\delta<1$, let $d=(n-s_{\max}-p)q$ and $t_{\mathrm{cap}}=\log\bigl((4m/\delta)\sum_{j=0}^{s_{\max}}\binom nj\bigr)$. Require $d>4t_{\mathrm{cap}}$, which makes $L_-=\sigma^2(d-2\sqrt{d\,t_{\mathrm{cap}}})$ positive. The noise bounds used below are
\begin{align*}
    v_\delta&=\sigma\bigl(\sqrt q+\sqrt{2\log(4N/\delta)}\bigr),
    & f_\delta&=\sigma\bigl(\sqrt{nq}+\sqrt{2\log(4m/\delta)}\bigr),\\
    \nu_\delta&=\sigma\bigl(\sqrt p+\sqrt q+\sqrt{2\log(4|\mathfrak S|/\delta)}\bigr),
    & w_\delta&=\sqrt{c_X/h_-}\,\nu_\delta/\sqrt N.
\end{align*}

Let the candidate rank set $\mathcal R\subseteq\{1,\ldots,r_{\max}\}$ contain $r_*=\operatorname{rank}(\bs B^*)\ge1$, with $r_{\max}\le\min(p,q)$. Set $z_*=\sqrt{h_+}\|\bs B^*\|_F$ and define
\[
    Z_{\max}=\frac{(1+\kappa_0)z_*+\sqrt{r_{\max}}\,w_\delta}{1-\kappa_0},
    \qquad U=\frac{Z_{\max}+z_*}{\sqrt{h_-}}.
\]
Use $u=\ell_XU+v_\delta$ and $L_+=(\ell_{\mathrm{loc}}U+f_\delta)^2$ in the score comparison above. For $b>0$, require $\sqrt N\|\bs C^*_{i\cdot}\|_2\ge D_{\min}>2u$ for each $i\in S_*$. Set $v=D_{\min}-u$, require a grid point in $(u/\sqrt N,v/\sqrt N]$ at each local fit, and impose \eqref{eq:hbic_support_margin}. For $b=0$, require $a>u^2/L_-$ alone.

Write $d_j(\bs A)$ for the $j$th largest singular value, with $d_j(\bs A)=0$ beyond the matrix dimensions. Let $s_0=\sqrt{Nh_-(1-\kappa_0)}\,d_{r_*}(\bs B^*)$ and $K_X=\sqrt{Nc_X/h_-}$. For $t\ge0$ and $T\ge1$, define
\begin{align*}
    e_t&=(2\kappa_0)^t z_*+\frac{2\sqrt{2r_*}\,w_\delta}{1-2\kappa_0},\\
    \Xi_T&=\left(K_Xe_T+\sqrt{2r_*}\,\nu_\delta\right)^2
         +K_X^2(e_T+e_{T-1})^2.
\end{align*}

\begin{proposition}[Joint support and rank recovery]
\label{prop:joint_support_rank}
Suppose the preceding conditions hold. Each candidate fit starts at zero and takes at least $T\ge1$ exact rank-constrained updates before scoring. The quadratic RSC uses the penalty $\mu r$ at candidate rank $r$. If $s_0>\nu_\delta$ and
\begin{equation}\label{eq:joint_rank_margin}
    \nu_\delta^2+\Xi_T<\mu<(s_0-\nu_\delta)^2-\Xi_T,
\end{equation}
then, with probability at least $1-\delta-\varepsilon_X$, every hBIC update recovers its local contamination support and RSC selects $r_*$.
\end{proposition}

\begin{proof}
Fix $\bs X\in\mathcal D$. Gaussian norm bounds and a union bound give $\max_i\|\bs{\mathcal E}_{i\cdot}\|_2\le v_\delta$ and $\max_k\|\bs{\mathcal E}_{\mathcal I_k}\|_F\le f_\delta$, each with failure probability at most $\delta/4$. For $S\in\mathfrak S$, let $\bs Q_{S^c}$ be an orthonormal basis for the column space of $\bs X_{S^c}$, which has dimension $p$ by \eqref{eq:joint_recovery_design}. Conditional on $\bs X$, the entries of $\bs Q_{S^c}^\top\bs{\mathcal E}_{S^c}$ are independent $\mathcal N(0,\sigma^2)$. The Gaussian spectral norm bound \citep[Lemma~3]{bunea2011optimal}, summed over $\mathfrak S$, gives $\|\bs Q_{S^c}^\top\bs{\mathcal E}_{S^c}\|_2\le\nu_\delta$ for all $S\in\mathfrak S$, with failure probability at most $\delta/4$.

For $J\subseteq\mathcal I_k$ with $|J|\ge n-s_{\max}$, let $\Pi_J^\perp$ project onto the orthogonal complement of the column space of $\bs X_J$. Conditional on $\bs X$, $\|\Pi_J^\perp\bs{\mathcal E}_J\|_F^2/\sigma^2$ has a chi-squared distribution with $(|J|-\operatorname{rank}(\bs X_J))q\ge d$ degrees of freedom. Use $\Pr(\chi_d^2\le d-2\sqrt{dx})\le e^{-x}$ at $x=t_{\mathrm{cap}}$ and sum over these sets and machines. This gives
\begin{equation}\label{eq:joint_recovery_rss}
    \|\bs{\mathcal E}_J-\bs X_J\bs A\|_F^2
    \ge \|\Pi_J^\perp\bs{\mathcal E}_J\|_F^2\ge L_-
    \qquad\text{for every }\bs A\in\mathbb R^{p\times q},
\end{equation}
with failure probability at most $\delta/4$. The intersection $\mathcal E$ of the four noise events therefore satisfies $\Pr(\mathcal E\mid\bs X)\ge1-\delta$.

Work on $\mathcal E$ and write $I=S_*^c$, $\bs Z=\bs H^{1/2}\bs B$, and $\bs Z_*=\bs H^{1/2}\bs B^*$. Whenever $\|\bs Z\|_F\le Z_{\max}$, we have $\|\bs B-\bs B^*\|_F\le U$. The clean residuals then have norms at most $u$ and RSS at most $L_+$ on each machine. The contaminated residual norms are at least $v$ when $b>0$. Any candidate containing the true support and satisfying the row cap retains only clean rows, so \eqref{eq:joint_recovery_rss} gives its RSS lower bound $L_-$. The hBIC score comparison thus recovers the true support.

With the true support, the adjusted gradient is $\bs g=\bs X_I^\top(\bs Y_I-\bs X_I\bs B)/N$. In the $\bs Z$ coordinates, \eqref{eq:prob_B} projects $\bs Z+\bs H^{-1/2}\bs g$ onto matrices of rank at most $r$ in Frobenius norm. Define $\bs D=\bs I_p-\bs H^{-1/2}\bs\Sigma_I\bs H^{-1/2}$ and $\bs W=\bs H^{-1/2}\bs X_I^\top\bs{\mathcal E}_I/N$. Substituting $\bs Y_I=\bs X_I\bs B^*+\bs{\mathcal E}_I$ gives
\[
    \bs Z^+=[\bs D\bs Z+(\bs I_p-\bs D)\bs Z_*+\bs W]_r ,
\]
where $[\cdot]_r$ truncates to the first $r$ singular values. By \eqref{eq:joint_recovery_design} and the projected noise bound, $\|\bs D\|_2\le\kappa_0$, $\|\bs Z_*\|_F\le z_*$, and $\|\bs W\|_2\le w_\delta$. Weyl's inequality gives $\|\bs Z^+\|_F\le\kappa_0\|\bs Z\|_F+(1+\kappa_0)z_*+\sqrt{r_{\max}}\,w_\delta\le Z_{\max}$. Starting from zero, induction gives the correct support at every update for each $r\in\mathcal R$.

At $r=r_*$, the matrix $\bs Z_*$ is feasible for the coefficient update. Comparing its squared distance to $\bs D\bs Z+(\bs I_p-\bs D)\bs Z_*+\bs W$ with that of $\bs Z^+$ gives
\[
    \|\bs Z^+-\bs Z_*\|_F
    \le 2\kappa_0\|\bs Z-\bs Z_*\|_F+2\sqrt{2r_*}\,w_\delta.
\]
The noise term uses $\operatorname{rank}(\bs Z^+-\bs Z_*)\le2r_*$. Iterating from zero yields $\|\bs Z^{(t)}-\bs Z_*\|_F\le e_t$.

Let $L_r^0=\min_{\operatorname{rank}(\bs B)\le r}\|\bs Y_I-\bs X_I\bs B\|_F^2$ be the optimal clean-sample RSS and set $g_r=\|\bs Y_I-\bs X_I\hat{\bs B}_r\|_F^2-L_r^0\ge0$. In Algorithm~\ref{alg:dist_robust}, the returned contamination estimate uses the coefficient $\bs B_r^-$ just before the last update. It equals $(\bs Y_{S_*}-\bs X_{S_*}\bs B_r^-)/\sqrt N$ on $S_*$ and vanishes on $I$. Hence the RSS in the RSC is
\begin{equation}\label{eq:joint_rsc_rss}
    \widehat L_r=L_r^0+g_r+\|\bs X_{S_*}(\hat{\bs B}_r-\bs B_r^-)\|_F^2 .
\end{equation}

To bound $g_{r_*}$, let $\bs V=\bs X_I(\bs B-\bs B^*)$ for $\operatorname{rank}(\bs B)\le r_*$. Since $\operatorname{rank}(\bs V)\le2r_*$, the projected noise bound gives $|\langle\bs{\mathcal E}_I,\bs V\rangle|\le\sqrt{2r_*}\,\nu_\delta\|\bs V\|_F$. Expanding $\|\bs{\mathcal E}_I-\bs V\|_F^2$ and completing the square gives $L_{r_*}^0\ge\|\bs{\mathcal E}_I\|_F^2-2r_*\nu_\delta^2$. Applying the inner-product bound at $\hat{\bs B}_{r_*}$ then gives $g_{r_*}\le(\|\bs X_I(\hat{\bs B}_{r_*}-\bs B^*)\|_F+\sqrt{2r_*}\,\nu_\delta)^2$. Because $e_t$ is nonincreasing and the fit takes at least $T$ updates, this prediction error is at most $K_Xe_T$. The last term of \eqref{eq:joint_rsc_rss} at $r_*$ is at most $K_X^2(e_T+e_{T-1})^2$. Thus $\widehat L_{r_*}-L_{r_*}^0\le\Xi_T$, and $\widehat L_r\ge L_r^0$ for every competing rank.

Write $\bs F=\bs Q_I^\top\bs Y_I$. Since $\bs Q_I^\top\bs X_I$ is invertible, the clean fit is a best rank-$r$ approximation of $\bs F$ in the $\bs Q_I$ coordinates. Its RSS is $L_r^0=\|(\bs I-\bs Q_I\bs Q_I^\top)\bs Y_I\|_F^2+\sum_{j>r}d_j(\bs F)^2$. Raising the rank from $j-1$ to $j$ therefore changes the clean RSC score by $\mu-d_j(\bs F)^2$. The bound $\bs\Sigma_I\succeq(1-\kappa_0)\bs H$ gives $d_{r_*}(\bs X_I\bs B^*)\ge s_0$. Weyl's inequality applied to $\bs F=\bs Q_I^\top\bs X_I\bs B^*+\bs Q_I^\top\bs{\mathcal E}_I$ gives $d_{r_*}(\bs F)\ge s_0-\nu_\delta$ and $d_{r_*+1}(\bs F)\le\nu_\delta$. By \eqref{eq:joint_rank_margin}, each rank step away from $r_*$ increases the clean score by more than $\Xi_T$. Combining this gap with \eqref{eq:joint_rsc_rss} gives $\widehat L_{r_*}+\mu r_*<\widehat L_r+\mu r$ for every competing $r\in\mathcal R$. Finally, $\Pr(\mathcal E\cap\mathcal D)\ge(1-\delta)(1-\varepsilon_X)\ge1-\delta-\varepsilon_X$.
\end{proof}

For the design in Assumption~\ref{ass:design_noise}, the discrepancy in \eqref{eq:joint_recovery_design} is at most $h_-^{-1}(\|\hat{\bs\Sigma}_1-\hat{\bs\Sigma}\|_2+\sup_{S\in\mathfrak S}\|\bs X_S\|_2^2/N)$. Lemmas~\ref{lemma:cov_difference}, \ref{lemma:min_eigenvalue}, and \ref{lemma:global_spectral_norm} control these terms under the sample-size condition with $mb$ in place of $O$. A sufficiently large sample-size constant makes the bound smaller than $1/2$. Sub-Gaussian concentration gives the row and local design bounds with $\ell_X\lesssim\sqrt{p+\log N}$ and $\ell_{\mathrm{loc}}\lesssim\sqrt n+\sqrt p+\sqrt{\log N}$. Together these bounds give $\varepsilon_X\le c'n^{-c}$.

For an explicit hBIC calibration, suppose $d\gtrsim nq$, $t_{\mathrm{cap}}\le d/16$, $\ell_X^2\lesssim p+\log N$, $\ell_{\mathrm{loc}}^2\lesssim n$, and $U\lesssim\sigma$. When $h_-$ is bounded away from zero and $h_+$ and $c_X$ are bounded above, the bound on $U$ follows from $\|\bs B^*\|_F\lesssim\sigma$ and $r_{\max}\nu_\delta^2/N\lesssim\sigma^2$. With $h_\delta=p+q+\log(N/\delta)$, we have $u^2\lesssim\sigma^2h_\delta$, $L_-\gtrsim nq\sigma^2$, and $L_+\lesssim nq\sigma^2$. Taking $a=A h_\delta/(nq)$ for a sufficiently large $A$ ensures $a>u^2/L_-$.

For $b>0$, suppose $ab\le1$ and $D_{\min}$ exceeds a sufficiently large multiple of $\sqrt A\,\sigma\sqrt{h_\delta}$. Then $v>u$ and $v^2>(e-1)aL_+$. Since $e^{ab}-1\le(e-1)ab$, the second inequality in \eqref{eq:hbic_support_margin} follows. This choice corresponds to $\gamma_{\bs C}=A h_\delta/(q^2\log n)$ in Section~\ref{sec:exp:sim}. The rank penalty $\mu=\gamma_{\bs B}(N+q)$ must satisfy \eqref{eq:joint_rank_margin}.

\section{Technical Lemmas}
\begin{lemma}\label{lemma:Xnoise_bound}
Under Assumptions~\ref{ass:design_noise} and \ref{ass:sample_size}, there are constants $C_3,c_1,c_2>0$, depending only on the design bounds, such that for every $\epsilon\in(0,1)$,
\begin{equation}
    \Pr\left\{\left\|\frac{\bs X^\top\bs{\mathcal E}}{N}\right\|_2
    > C_3\sigma\sqrt{\frac{p+q+\log(2/\epsilon)}{N}}\right\}
    \le \epsilon+c_1e^{-c_2N}.
\end{equation}
\end{lemma}

\begin{proof}
Write $\bs A=\bs X^\top\bs{\mathcal E}/N$ and let
$\mathcal G_X=\{\|\bs X^\top\bs X/N\|_2\le C_X\}$ for a sufficiently large fixed $C_X$. Assumption~\ref{ass:sample_size} gives $N\ge C_0p$ for a sufficiently large $C_0$. The spectral norm bound for matrices with independent isotropic sub-Gaussian rows, applied to $\bs X\bs\Sigma^{-1/2}$ with deviation parameter $\sqrt N$, gives $\Pr(\mathcal G_X^c)\le c_1e^{-c_2N}$ \citep[Theorem~4.6.1]{vershynin2018high}. Here we use $\|\bs\Sigma\|_2\le C_U$ to choose $C_X$.

Fix $\bs X$ in $\mathcal G_X$ and unit vectors $\bs u\in\mathbb R^p$ and $\bs v\in\mathbb R^q$. Conditional on $\bs X$, the noise entries remain independent, centered, and $\sigma$-sub-Gaussian. The bound for a weighted sum of independent sub-Gaussian variables gives
\[
    \left\|\bs u^\top\bs A\bs v\right\|_{\psi_2\mid\bs X}
    \le \frac{K\sigma}{N}
        \left\{\sum_{i=1}^N\sum_{j=1}^q(\bs X_{i\cdot}\bs u)^2 v_j^2\right\}^{1/2}
    \le K\sigma\sqrt{\frac{C_X}{N}},
\]
where $K$ is an absolute constant and the conditional norm is taken with respect to the noise distribution given $\bs X$.

Take $1/4$-nets $\mathcal M$ and $\mathcal N$ of the two unit spheres with cardinalities at most $9^p$ and $9^q$. The spectral norm is at most $2\max_{\bs u\in\mathcal M,\bs v\in\mathcal N}|\bs u^\top\bs A\bs v|$ \citep[Corollary~4.2.13 and Exercise~4.4.3]{vershynin2018high}. The conditional sub-Gaussian tail bound and a union bound show that, for a sufficiently large $C_3$, the probability of exceeding the stated threshold is at most $\epsilon$ for each $\bs X$ in $\mathcal G_X$. Integrating the conditional bound over $\mathcal G_X$ and adding $\Pr(\mathcal G_X^c)$ gives the result.
\end{proof}

\begin{lemma}\label{lemma:central_covariance}
Under Assumptions 1 and 2, for the central machine $\mathcal{I}_1$ with local sample size $n$, the local sample covariance matrix satisfies the following concentration inequality:
\begin{equation}
    P\left( \left\| \frac{1}{n} \bs{X}_{\mathcal{I}_1 \cdot}^\top \bs{X}_{\mathcal{I}_1 \cdot} - \bs \Sigma \right\|_2 \ge\underbrace{\left(C + \sqrt{2/c}\right)}_{:= C_{X,1}} \sqrt{\frac{p + \log n}{n}} \right) \le \mathcal{O}(e^{-c \log n}),
\end{equation}
where $C,c$ are two fixed universal positive constants.
\end{lemma}
\begin{proof}
By Remark 5.40 of \citet{vershynin2010introduction}, for any $t > 0$, we have
\begin{equation*}
    P\left( \left\| \frac{1}{n} \bs{X}_{\mathcal{I}_1 \cdot}^\top \bs{X}_{\mathcal{I}_1 \cdot} - \Sigma \right\|_2 > \max(\iota, \iota^2) \right) \le 2e^{-c t^2},
\end{equation*}
where $\iota = C\sqrt{\frac{p}{n}} + \frac{t}{\sqrt{n}}$ and $C,c$ are two fixed universal positive constants.

Let $t = \sqrt{2/c}\sqrt{p + \log n}$. Then,
\begin{equation*}
    \iota = C\sqrt{\frac{p}{n}} + \sqrt{2/c}\sqrt{\frac{p + \log n}{n}} \le \left(C + \sqrt{2/c}\right)\sqrt{\frac{p + \log n}{n}}.
\end{equation*}

Under the sample size condition in Assumption 2, we obtain
\begin{equation*}
    P\left( \left\| \frac{1}{n} \bs{X}_{\mathcal{I}_1 \cdot}^\top \bs{X}_{\mathcal{I}_1 \cdot} - \Sigma \right\|_2 \ge \left(C + \sqrt{2/c}\right) \sqrt{\frac{p + \log n}{n}} \right) \le \mathcal{O}(e^{-c \log n}).
\end{equation*}
This completes the proof.
\end{proof}

\begin{lemma}\label{lemma:local_spectral_norm}
Under Assumptions 1 and 2, for a given constant $C_s \ge 1$, there exists an absolute constant $c > 0$ such that the local sub-matrices bounded by the contamination size satisfy:
\begin{equation}\label{eq:local_spectral_norm}
    P\left( \sup_{k \in [m]} \sup_{\mathcal{O}_k \subset \mathcal{I}_k: |\mathcal{O}_k| \le C_s o_k} \|\bs{X}_{\mathcal{O}_k \cdot}\|_2 > \underbrace{\sqrt{C_U + 2C}}_{:= C_{X,2}} \sqrt{C_s} \sqrt{p + o_k \log N} \right) \le \mathcal{O}(e^{-c \log N}),
\end{equation}
where $C$ is a fixed universal positive constant.
\end{lemma}

\begin{proof}
For a fixed machine $k \in [m]$ and a fixed row subset $\mathcal{O}_k \subset \mathcal{I}_k$ with cardinality $|\mathcal{O}_k| = C_s o_k$, we consider the sample covariance matrix $\frac{1}{|\mathcal{O}_k|} \bs{X}_{\mathcal{O}_k \cdot}^\top \bs{X}_{\mathcal{O}_k \cdot}$. According to Exercise 9.2.5 of \citet{vershynin2018high}, for any $u_k > 0$, there exist absolute constants $C, c > 0$ such that
\begin{equation*}
    P\left( \left\| \frac{1}{|\mathcal{O}_k|} \bs{X}_{\mathcal{O}_k \cdot}^\top \bs{X}_{\mathcal{O}_k \cdot} - \Sigma \right\|_2 > C\left( \frac{p}{|\mathcal{O}_k|} \vee \sqrt{\frac{p}{|\mathcal{O}_k|}} \vee \frac{u_k}{|\mathcal{O}_k|} \vee \sqrt{\frac{u_k}{|\mathcal{O}_k|}} \right) \right) \le 2e^{-u_k}.
\end{equation*}

By setting $u_k = 2C_s(o_k \log N + p)$, we then apply the union bound over all machines $k \in [m]$ and all subsets $\mathcal{O}_k \subset \mathcal{I}_k$ satisfying $|\mathcal{O}_k| \le C_s o_k$. The total number of such subsets is bounded by $\sum_{k=1}^m \binom{n}{C_s o_k}$. Consequently, the uniform failure probability is controlled by
\begin{equation*}
    \sum_{k=1}^m \binom{n}{C_s o_k} 2e^{-u_k} \le \sum_{k=1}^m \left(\frac{en}{C_s o_k}\right)^{C_s o_k} 2 \exp\left(-2C_s(o_k \log N + p)\right) \le \mathcal{O}(e^{-c \log N}).
\end{equation*}

Therefore, with probability at least $1 - \mathcal{O}(e^{-c \log N})$, the following inequality holds uniformly after multiplying by $|\mathcal{O}_k|$:
\begin{equation*}
    \left\| \bs{X}_{\mathcal{O}_k \cdot}^\top \bs{X}_{\mathcal{O}_k \cdot} - |\mathcal{O}_k|\Sigma \right\|_2 \le 2C \cdot C_s (p + o_k \log N).
\end{equation*}

To bound the spectral norm of $\bs{X}_{\mathcal{O}_k \cdot}$, we utilize the triangle inequality on the squared spectral norm:
\begin{equation*}
    \|\bs{X}_{\mathcal{O}_k \cdot}\|_2^2 = \left\| \bs{X}_{\mathcal{O}_k \cdot}^\top \bs{X}_{\mathcal{O}_k \cdot} \right\|_2 \le \||\mathcal{O}_k|\Sigma\|_2 + \left\| \bs{X}_{\mathcal{O}_k \cdot}^\top \bs{X}_{\mathcal{O}_k \cdot} - |\mathcal{O}_k|\Sigma \right\|_2.
\end{equation*}
Given the bounded eigenvalue assumption $\|\Sigma\|_2 \le C_U$, the expected covariance component is bounded by $\||\mathcal{O}_k|\Sigma\|_2 \le C_s o_k C_U$. Combining this with the uniform deviation bound yields
\begin{equation*}
    \|\bs{X}_{\mathcal{O}_k \cdot}\|_2^2 \le C_s o_k C_U + 2C \cdot C_s (p + o_k \log N)\le C_s (C_U + 2C)(p + o_k \log N).
\end{equation*}

Therefore,
\begin{equation*}
    \|\bs{X}_{\mathcal{O}_k \cdot}\|_2 \le \sqrt{C_s} \sqrt{C_U + 2C} \sqrt{p + o_k \log N}.
\end{equation*}
This completes the proof.
\end{proof}

Following the similar argument in Lemma \ref{lemma:local_spectral_norm}, we immediately given the following lemma.

\begin{lemma}\label{lemma:global_spectral_norm}
Under Assumptions 1 and 2, for a given constant $C_s \ge 1$, there exists an absolute constant $c > 0$ such that the local sub-matrices bounded by the contamination size satisfy:
\begin{equation}\label{eq:global_spectral_norm}
    P\left( \sup_{\mathcal{O}_\mathrm{full} \subset [N]: |\mathcal{O}_\mathrm{full}| \le (C_s+1) O} \|\bs{X}_{\mathcal{O}_\mathrm{full} \cdot}\|_2 > C_{X,2} \sqrt{C_s+1} \sqrt{p + O \log N} \right) \le \mathcal{O}(e^{-c \log N}),
\end{equation}
where $C$ is a fixed universal positive constant.
\end{lemma}

\begin{lemma}\label{lemma:min_eigenvalue}
Under Assumptions 1 and 2, the minimum eigenvalue of the local sample covariance matrix $\hat{\bs \Sigma}_1 = \frac{1}{n} \bs{X}_{\mathcal{I}_1 \cdot}^\top \bs{X}_{\mathcal{I}_1 \cdot}$ satisfies the following tail bound:
\begin{equation}
    P\left( \Lambda_{\min} (\hat{\bs \Sigma}_1) \le \frac{C_L}{2} \right) \le \mathcal{O}(e^{-c \log n}).
\end{equation}
\end{lemma}

\begin{proof}
Since both $\bs \Sigma$ and $\hat{\bs \Sigma}_1 = \frac{1}{n}\bs{X}_{\mathcal{I}_1 \cdot}^\top \bs{X}_{\mathcal{I}_1 \cdot}$ are symmetric positive semi-definite matrices, their eigenvalues coincide with their singular values. By Weyl's inequality, we have:
\begin{equation*}
    \Lambda_{\min}(\hat{\bs \Sigma}_1) \ge \Lambda_{\min}(\bs \Sigma) - \|\hat{\bs \Sigma}_1 - \bs \Sigma\|_2.
\end{equation*}

Consequently, by Lemma \ref{lemma:central_covariance}, the spectral norm deviation is bounded by $C_{X,1} \sqrt{\frac{p + \log n}{n}}$ with high probability. Following the sample size assumption 2, we have
\begin{equation*}
    C_{X,1} \sqrt{\frac{p + \log n}{n}} \le \frac{C_L}{2}.
\end{equation*}

Then, conditionally on the ``good'' event
\begin{equation*}
    \mathcal{A} = \left\{ \|\hat{\bs \Sigma}_1 - \bs \Sigma\|_2 \le C_{X,1} \sqrt{\frac{p + \log n}{n}} \right\},
\end{equation*}
Weyl's inequality directly implies:
\begin{equation*}
    \Lambda_{\min}(\hat{\bs \Sigma}_1) \ge \Lambda_{\min}(\bs \Sigma) - \frac{C_L}{2} \ge C_L - \frac{C_L}{2} = \frac{C_L}{2}.
\end{equation*}

Hence, the occurrence of the ``bad'' event implies that the event $\mathcal{A}$ must have failed:
\begin{equation*}
    \left\{ \Lambda_{\min}(\hat{\bs \Sigma}_1) \le \frac{C_L}{2} \right\} \subseteq \mathcal{A}^c.
\end{equation*}

Therefore, utilizing the concentration probability established in Lemma \ref{lemma:central_covariance}, we obtain the final bound:
\begin{equation*}
    P\left( \Lambda_{\min}(\hat{\bs \Sigma}_1) \le \frac{C_L}{2} \right) \le P(\mathcal{A}^c) \le \mathcal{O}(e^{-c \log n}).
\end{equation*}
This completes the proof.
\end{proof}

\begin{lemma}\label{lemma:inverse_spectral_norm}
Under Assumptions 1 and 2, when the local sample size $n$ is sufficiently large, the spectral norm of the inverse local sample covariance matrix $\hat{\bs \Sigma}_1^{-1} = (n^{-1} \bs{X}_{\mathcal{I}_1 \cdot}^\top \bs{X}_{\mathcal{I}_1 \cdot})^{-1}$ satisfies the following tail bound:
\begin{equation}
    P\left( \|\hat{\bs \Sigma}_1^{-1}\|_2 \le \frac{2}{C_L} \right) \ge 1 - \mathcal{O}(e^{-c \log n}).
\end{equation}
\end{lemma}

\begin{proof}
For any symmetric positive definite matrix, the spectral norm of its inverse is equal to the reciprocal of its smallest eigenvalue:
\begin{equation*}
    \|\hat{\bs \Sigma}_1^{-1}\|_2 = \Lambda_{\max}(\hat{\bs \Sigma}_1^{-1}) = \frac{1}{\Lambda_{\min}(\hat{\bs \Sigma}_1)}.
\end{equation*}

By Lemma \ref{lemma:min_eigenvalue}, we have established that with probability at least $1 - \mathcal{O}(e^{-c \log n})$, the minimum eigenvalue is bounded below:
\begin{equation*}
    \Lambda_{\min}(\hat{\bs \Sigma}_1) \ge \frac{C_L}{2}.
\end{equation*}

Conditioned on this high-probability event, we have:
\begin{equation*}
    \|\hat{\bs \Sigma}_1^{-1}\|_2 = \frac{1}{\Lambda_{\min}(\hat{\bs \Sigma}_1)} \le \frac{1}{C_L/2} = \frac{2}{C_L}.
\end{equation*}
This completes the proof.
\end{proof}

\begin{lemma}\label{lemma:cov_difference}
Under Assumptions 1 and 2, we have
\begin{equation}
    P\left( \|\hat{\bs \Sigma}_1 - \hat{\bs \Sigma}\|_2 > C_{X,1} \left( \sqrt{\frac{p + \log n}{n}} + \sqrt{\frac{p + \log n}{N}} \right) \right) \le \mathcal{O}(e^{-c \log n}).
\end{equation}

\end{lemma}

\begin{proof}
By the triangle inequality, the spectral norm of the difference between the local and global sample covariance matrices can be bounded by their respective deviations from the population covariance matrix $\bs \Sigma$:
\begin{equation}\label{eq:triangle_cov}
    \|\hat{\bs \Sigma}_1 - \hat{\bs \Sigma}\|_2 = \|\hat{\bs \Sigma}_1 - \bs \Sigma + \bs \Sigma - \hat{\bs \Sigma}\|_2 \le \|\hat{\bs \Sigma}_1 - \bs \Sigma\|_2 + \|\hat{\bs \Sigma} - \bs \Sigma\|_2.
\end{equation}

Let $\mathcal{A}_1$ denote this ``good'' event
\begin{equation*}
    \mathcal{A}_1 = \left\{ \|\hat{\bs \Sigma}_1 - \bs \Sigma\|_2 \le C_{X,1} \sqrt{\frac{p + \log n}{n}} \right\}.
\end{equation*}
By Lemma \ref{lemma:central_covariance}, $\mathcal{A}_1$ holds with probability at least $1 - \mathcal{O}(e^{-c \log n})$.

Let the global ``good'' event $\mathcal{A}_N$:
\begin{equation*}
    \mathcal{A}_N = \left\{ \|\hat{\bs \Sigma} - \bs \Sigma\|_2 \le C_{X,1} \sqrt{\frac{p + \log n}{N}} \right\}.
\end{equation*}
Similarly, $\mathcal{A}_N$ holds with probability at least $1 - \mathcal{O}(e^{-c \log n})$.

Conditioned on the intersection of these two events $\mathcal{A}_1 \cap \mathcal{A}_N$, substituting the upper bounds into (\ref{eq:triangle_cov}) directly yields:
\begin{equation*}
    \|\hat{\bs \Sigma}_1 - \hat{\bs \Sigma}\|_2 \le C_{X,1} \left( \sqrt{\frac{p + \log n}{n}} + \sqrt{\frac{p + \log n}{N}} \right).
\end{equation*}

To bound the probability of the complementary (failure) event, we apply the union bound:
\begin{equation*}
    P\left( (\mathcal{A}_1 \cap \mathcal{A}_N)^c \right) = P(\mathcal{A}_1^c \cup \mathcal{A}_N^c) \le P(\mathcal{A}_1^c) + P(\mathcal{A}_N^c) \le \mathcal{O}(e^{-c \log n}).
\end{equation*}

Consequently, the stated concentration inequality holds with probability at least $1 - \mathcal{O}(e^{-c \log n})$. This completes the proof.
\end{proof}

\begin{lemma}\label{lemma:partial_noise}
    Suppose $\mathcal{I}_k \subset [N]$ for blocks $k \in [m]$. Then, there exist absolute constants $C', c > 0$ such that:
    \begin{equation}
        P\left( \sup_{k \in [m]} \sup_{\substack{\mathcal{O}_k \subset \mathcal{I}_k \\ |\mathcal{O}_k| \le C_s o_k}} \|\bs{\mathcal{E}}_{\mathcal{O}_k \cdot}\|_F > C' \sigma \sqrt{C_s o_k} (\sqrt{q} + \sqrt{\log N}) \right) \le \mathcal{O}(e^{-c \log N}).
    \end{equation}

\end{lemma}

\begin{proof}

    For any $k \in [m]$ and $\mathcal{O}_k \subset \mathcal{I}_k$ with $|\mathcal{O}_k| \le C_s o_k$, we have
    \begin{equation*}
        \|\bs{\mathcal{E}}_{\mathcal{O}_k \cdot}\|_F^2 = \sum_{i \in \mathcal{O}_k} \|\bs{e}_i\|_2^2 \le |\mathcal{O}_k| \max_{i \in [N]} \|\bs{e}_i\|_2^2 \le C_s o_k \max_{i \in [N]} \|\bs{e}_i\|_2^2.
    \end{equation*}
    Taking square roots on both sides yields
    \begin{equation}\label{eq:frobenius_bound}
        \|\bs{\mathcal{E}}_{\mathcal{O}_k \cdot}\|_F \le \sqrt{C_s o_k} \max_{i \in [N]} \|\bs{e}_i\|_2.
    \end{equation}
    Therefore,
    \begin{equation*}
        \sup_{k \in [m]} \sup_{\substack{\mathcal{O}_k \subset \mathcal{I}_k \\ |\mathcal{O}_k| \le C_s o_k}} \|\bs{\mathcal{E}}_{\mathcal{O}_k \cdot}\|_F \le \sqrt{C_s o_k} \max_{i \in [N]} \|\bs{e}_i\|_2.
    \end{equation*}

     By Theorem 3.1.1 in \citet{vershynin2018high}, there exists an absolute constant $C_1 > 0$ such that for any $i \in [N]$ and $t > 0$:
    \begin{equation*}
        P\left( \|\bs{e}_i\|_2 > C_1 \sigma (\sqrt{q} + t) \right) \le 2\exp(-t^2).
    \end{equation*}
    Applying a union bound over $i \in [N]$:
    \begin{equation*}
        P\left( \max_{i \in [N]} \|\bs{e}_i\|_2 > C_1 \sigma (\sqrt{q} + t) \right) \le 2N\exp(-t^2).
    \end{equation*}

    Choosing $t = C_2 \sqrt{\log N}$ for some $C_2 > 1$, the failure probability satisfies
    \begin{equation*}
        2N\exp(-C_2^2 \log N) = 2 \exp((1-C_2^2) \log N) = \mathcal{O}(e^{-c \log N}),
    \end{equation*}
    where $c = C_2^2 - 1 > 0$. With probability at least $1 - \mathcal{O}(e^{-c \log N})$,
    \begin{equation}\label{eq:row_norm_bound}
        \max_{i \in [N]} \|\bs{e}_i\|_2 \le C_1 \sigma (\sqrt{q} + C_2 \sqrt{\log N}) \le C' \sigma (\sqrt{q} + \sqrt{\log N}),
    \end{equation}
    where $C' = C_1 \max(1, C_2)$. Combining \eqref{eq:frobenius_bound} and \eqref{eq:row_norm_bound}, we conclude that, with probability at least $1 - \mathcal{O}(e^{-c \log N})$,
    \begin{equation*}
        \sup_{k \in [m]} \sup_{\substack{\mathcal{O}_k \subset \mathcal{I}_k \\ |\mathcal{O}_k| \le C_s o_k}} \|\bs{\mathcal{E}}_{\mathcal{O}_k \cdot}\|_F \le C' \sigma \sqrt{C_s o_k} (\sqrt{q} + \sqrt{\log N}).
    \end{equation*}
    The proof is complete.
\end{proof}

\begin{lemma}\label{lemma:spectral_norm_X1}
Under Assumption 1, there exist absolute constants $C,c>0$ such that
\begin{equation}
    \Pr\!\left(
    \|\bs{X}_{\mathcal{I}_1 \cdot}\|_2
    > \underbrace{C \sqrt{C_U}}_{:= C_{X,3}}
    \left(\sqrt{n}+\sqrt{p}+\sqrt{\log n}\right)
    \right)
    \le \mathcal{O}(e^{-c\log n}).
\end{equation}

\end{lemma}

\begin{proof}
Since $\bs{X}_{\mathcal{I}_1 \cdot} \stackrel{d}{=} \bs{Z}_{\mathcal{I}_1 \cdot}\boldsymbol{\Sigma}^{1/2}$, we have
\begin{equation*}
    \|\bs{Z}_{\mathcal{I}_1 \cdot}\boldsymbol{\Sigma}^{1/2}\|_2
    \le \|\bs{Z}_{\mathcal{I}_1 \cdot}\|_2 \,\|\boldsymbol{\Sigma}^{1/2}\|_2
    \le \sqrt{C_U}\,\|\bs{Z}_{\mathcal{I}_1 \cdot}\|_2.
\end{equation*}
By Theorem 4.6.1 in \citet{vershynin2018high}, there exist absolute constants
$C,c>0$ such that for any $t>0$,
\begin{equation*}
    \Pr\!\big(\|\bs{Z}_{\mathcal{I}_1 \cdot}\|_2 > C(\sqrt{n}+\sqrt{p}+t)\big) \le 2e^{-ct^2}.
\end{equation*}
Therefore,
\begin{equation*}
    \Pr\!\left(
    \|\bs{X}_{\mathcal{I}_1 \cdot}\|_2 > C\sqrt{C_U}\left(\sqrt{n}+\sqrt{p}+t\right)
    \right) \le 2e^{-ct^2}.
\end{equation*}
Setting $t=\sqrt{\log n}$ yields
\begin{equation*}
    \Pr\!\left(
    \|\bs{X}_{\mathcal{I}_1 \cdot}\|_2 > C\sqrt{C_U}\left(\sqrt{n}+\sqrt{p}+\sqrt{\log n}\right)
    \right) \le 2n^{-c}.
\end{equation*}
This completes the proof.
\end{proof}

\section{Comparison of Full-Sample and Local Hessians and Motivation for the Surrogate Hessian}\label{app:compare}

In the contaminated-data setting, the higher-order derivatives of $\mathcal{L}_{\mathrm{full}}$ cannot be well approximated by those of $\mathcal{L}_1$. Specifically, for $\mathcal{L}_\mathrm{full}$, its high-order derivatives can be written as
\begin{equation}
\begin{split}
    \mathcal{L}_\mathrm{full}&(\Bar{\bs B}) -
    \mathcal{L}_\mathrm{full}(\Bar{\bs B}^-) - \langle \nabla_{\Bar{\bs B}} \mathcal{L}_\mathrm{full}(\Bar{\bs B}^-), \Bar{\bs B} - \Bar{\bs B}^- \rangle\\
&= \frac{1}{2}\mathrm{tr}\{(\Bar{\bs B} - \Bar{\bs B}^-)^\top
\bs H_{\mathrm{full}}
(\Bar{\bs B} - \Bar{\bs B}^-)\},
\end{split}
\end{equation}
where
\begin{equation}\label{eq:Hessian_Lfull}
   \bs H_{\mathrm{full}}= \begin{pmatrix}
\frac{\bs{X}^\top \bs{X}}{N} & \frac{\bs{X}^\top}{\sqrt{N}} \\
\frac{\bs{X}}{\sqrt{N}} & \bs{I}_N
\end{pmatrix}.
\end{equation}
In contrast, the high-order derivatives of $\mathcal{L}_1$ is
\begin{equation}
    \begin{split}
        &\mathcal{L}_1(\Bar{\bs B}) -
    \mathcal{L}_1(\Bar{\bs B}^-) - \langle \nabla_{\Bar{\bs B}} \mathcal{L}_1(\Bar{\bs B}^-), \Bar{\bs B} - \Bar{\bs B}^- \rangle\\
    & =\frac{1}{2}\mathrm{tr}\{ (\Bar{\bs B} -\Bar{\bs B}^-)^\top \bs H(\Bar{\bs B} - \Bar{\bs B}^-)\},
    \end{split}
\end{equation}
where
\begin{equation}\label{eq:hessian_L1}
    \bs H = \begin{pmatrix}
\frac{\bs{X}_{\mathcal{I}_1 \cdot}^\top \bs{X}_{\mathcal{I}_1 \cdot}}{n} & \frac{\sqrt{N}\bs{X}_{\mathcal{I}_1 \cdot}^\top}{n} & \bs 0 \\
\frac{\sqrt{N}\bs{X}_{\mathcal{I}_1 \cdot}}{n} & m\bs{I}_n & \bs 0\\
\bs 0 & \bs 0 & \bs 0
\end{pmatrix}.
\end{equation}

A direct comparison of \eqref{eq:Hessian_Lfull} and \eqref{eq:hessian_L1} highlights notable structural and scaling differences.  Specifically, the non-zero blocks in $\bs H$ exhibit inconsistent scaling compared to the full sample (e.g., $m\bs{I}_n$ versus $\bs{I}_N$), and the zero block entirely misses curvature information regarding the contamination parameters $C^*_{\mathcal{I}_k\cdot},k=2,3,\ldots,m$.

Notice that if we assume the rows of $\bs{X}$ are i.i.d. mean-zero with covariance $\boldsymbol{\Sigma}$, the expectation of the full-sample Hessian is a block-diagonal matrix
\begin{equation}
    \mathbb{E}(\bs H_{\mathrm{full}})=\begin{pmatrix} \boldsymbol{\Sigma} & \bs 0 \\ \bs 0 & \bs{I}_N \end{pmatrix}.
\end{equation}
Motivated by this observation, we consider the following block-diagonal matrix,
\begin{equation}
    \Bar{\bs H}=\begin{pmatrix}
    \frac{\bs{X}_{\mathcal{I}_1\cdot}^\top \bs{X}_{\mathcal{I}_1\cdot}}{n} & \bs 0 \\
    \bs 0 & \bs{I}_N
    \end{pmatrix},
\end{equation}
which coincides with the expectation of the full-sample Hessian.

\section{Additional Experiments}\label{app:exp}

This section supplements the main text with empirical validation of the theoretical dependence on the rank and contamination proportion, results under Laplace and $t_3$ noise, evaluations of outlier-row detection, experiments varying the signal strength, statistical significance tests, computational time comparisons, and results on the remaining real datasets.

\subsection{Empirical validation of theoretical dependence}\label{app:empir_theory}
\begin{figure}[!ht]
\centering
\includegraphics[width=0.8\linewidth]{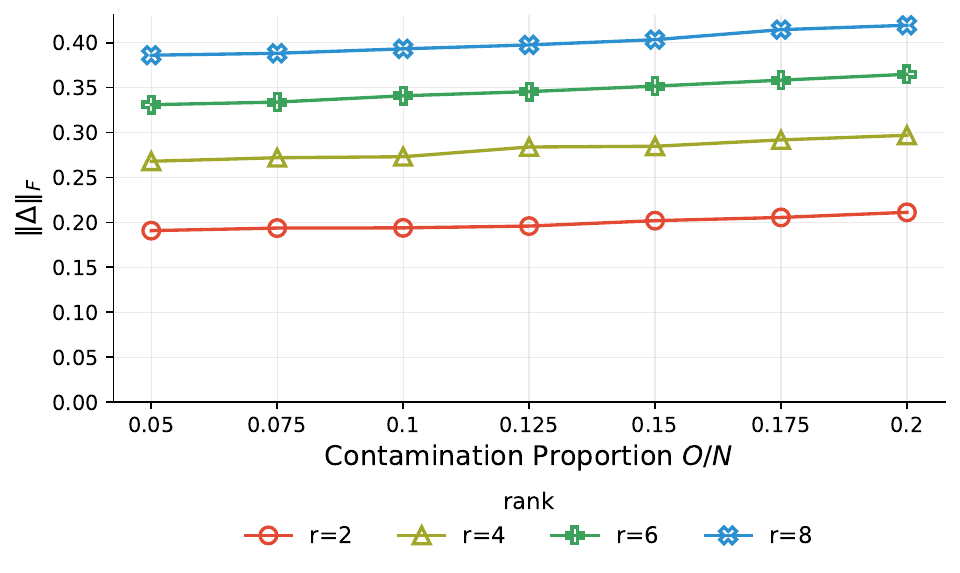}
\caption{Estimation error of D4R as rank and contamination increase. We use the basic simulation setup with $m=20$, $n=200$, $p=15$, $q=40$, $a=1$, and Gaussian noise. Each point averages 100 replications.}
\label{fig:sim_rank_contam}
\end{figure}

Figure~\ref{fig:sim_rank_contam} shows that the estimation error increases with the rank and contamination proportion, consistent with the dependence characterized by our theoretical results (Theorem \ref{thm:round_U_error}).

\subsection{Effect of noise types}\label{app:noise_type}
Table~\ref{tab:sim41_noise_appendix} reports the estimation results under Laplace and $t_3$ noise, complementing the Normal and Cauchy results in the main text. D4R matches the Full-sample oracle up to rounding across all metrics and correctly recovers the true rank, whereas the competing methods are substantially less accurate.

\begin{table*}[!ht]
\centering
\scriptsize
\setlength{\tabcolsep}{4pt}
\caption{Estimation accuracy of all competing methods under Laplace and $t_3$ noise. Entries are mean (SE) over 100 replications; bold marks the best non-oracle result.}
\begin{tabular}{ll cccc cccc}
\toprule
& & \multicolumn{4}{c}{Laplace} & \multicolumn{4}{c}{$t_3$} \\
\cmidrule(lr){3-6}\cmidrule(lr){7-10}
Method & &  $\|\bs \Delta\|_F$ & $\|\bs \Delta\|_\infty$ & $\|\bs \Delta\|_\Sigma$ & $\hat{r}$ & $\|\bs \Delta\|_F$ & $\|\bs \Delta\|_\infty$ & $\|\bs \Delta\|_\Sigma$ & $\hat{r}$ \\
\midrule
Full-sample & & 0.238(0.002) & 0.038(0.001) & 0.208(0.001) & 3.0(0.0) & 0.213(0.002) & 0.034(0.001) & 0.186(0.001) & 3.0(0.0) \\
D4R         & & \textbf{0.240}(0.002) & \textbf{0.038}(0.001) & \textbf{0.210}(0.001) & \textbf{3.0}(0.0) & \textbf{0.242}(0.002) & \textbf{0.039}(0.001) & \textbf{0.210}(0.001) & \textbf{3.0}(0.0) \\
DC-D4R      & & 0.384(0.012) & 0.058(0.002) & 0.313(0.008) & 4.7(0.2) & 0.378(0.011) & 0.060(0.002) & 0.311(0.008) & 4.4(0.2) \\
Dist-CSL    & & 3.117(0.244) & 0.509(0.047) & 2.624(0.198) & 3.5(0.1) & 3.242(0.242) & 0.525(0.046) & 2.706(0.196) & 3.7(0.1) \\
Dist-QRR    & & 2.522(0.127) & 0.533(0.037) & 2.004(0.100) & 3.2(0.1) & 2.354(0.121) & 0.484(0.029) & 1.876(0.095) & 3.2(0.1) \\
Dist-RRR    & & 5.411(0.141) & 0.749(0.029) & 4.242(0.113) & 15.0(0.0) & 5.411(0.145) & 0.748(0.029) & 4.243(0.116) & 15.0(0.0) \\
\bottomrule
\end{tabular}
\label{tab:sim41_noise_appendix}
\end{table*}

Beyond estimation accuracy, we also examine how well each method recovers the support of the row-sparse contamination matrix. Table~\ref{tab:prf_noise} reports the precision, recall, and $F_1$ scores for outlier detection by the three methods that estimate the contamination matrix $\bs C$ (D4R, DC-D4R, and Dist-CSL). Under Normal, Laplace, and $t_3$ noise, D4R achieves near-perfect outlier detection, with precision, recall, and $F_1$ scores all close to $1$. DC-D4R performs similarly, indicating that the local hard-thresholding step reliably identifies contaminated observations. Under heavy-tailed Cauchy noise, D4R and DC-D4R retain near-perfect recall, but their precision decreases to approximately $0.53$--$0.55$. This result suggests that both methods identify nearly all contaminated observations but also flag some uncontaminated observations with extreme Cauchy noise as outliers. In contrast, Dist-CSL detects only a small proportion of the contaminated observations across all noise distributions.

\begin{table*}[!ht]
\centering
\caption{Precision, recall, and $F_1$ score (mean(SE) over 100 replications) of outlier-row detection under four noise distributions, for the three methods that estimate the contamination matrix $\bs C$; bold marks the best value per metric within each noise block.}
\begin{tabular}{llccc}
\toprule
Noise & Method & Precision & Recall & $F_1$ \\
\midrule
Normal  & D4R      & \textbf{1.0000}(0.0000) & \textbf{0.9997}(0.0001) & \textbf{0.9998}(0.0000) \\
        & DC-D4R   & 1.0000(0.0000) & 0.9960(0.0003) & 0.9980(0.0001) \\
        & Dist-CSL & 0.9012(0.0153) & 0.0294(0.0008) & 0.0568(0.0016) \\
\midrule
Laplace & D4R      & \textbf{1.0000}(0.0000) & \textbf{0.9997}(0.0001) & \textbf{0.9998}(0.0000) \\
        & DC-D4R   & 1.0000(0.0000) & 0.9962(0.0003) & 0.9981(0.0001) \\
        & Dist-CSL & 0.8816(0.0167) & 0.0293(0.0008) & 0.0565(0.0016) \\
\midrule
$t_3$   & D4R      & \textbf{1.0000}(0.0000) & \textbf{0.9997}(0.0001) & \textbf{0.9998}(0.0000) \\
        & DC-D4R   & 1.0000(0.0000) & 0.9960(0.0003) & 0.9980(0.0001) \\
        & Dist-CSL & 0.8954(0.0157) & 0.0294(0.0008) & 0.0568(0.0016) \\
\midrule
Cauchy  & D4R      & 0.5255(0.0012) & \textbf{0.9997}(0.0001) & 0.6888(0.0010) \\
        & DC-D4R   & \textbf{0.5538}(0.0012) & 0.9972(0.0002) & \textbf{0.7120}(0.0010) \\
        & Dist-CSL & 0.2543(0.0071) & 0.0281(0.0008) & 0.0503(0.0014) \\
\bottomrule
\end{tabular}
\label{tab:prf_noise}
\end{table*}

\subsection{Effect of contamination proportion}\label{app:outlier_prop}
We vary the contamination proportion $O/N$ over $\{0.05,0.10,0.15,0.20\}$ under Normal and Cauchy noise. Table~\ref{tab:sim42_l2} reports the Frobenius estimation error $\|\bs\Delta\|_F$ of all competing methods. Under Normal noise, D4R remains close to the Full-sample oracle, with its error increasing only slightly from $0.233$ to $0.260$ as $O/N$ increases from $0.05$ to $0.20$, whereas the competing methods deteriorate substantially. Under Cauchy noise, D4R remains comparatively stable, with errors ranging from $1.49$ to $1.66$. In contrast, the errors of Dist-CSL and Dist-RRR exceed $5$ and $9$, respectively, at $O/N=0.20$. D4R also correctly recovers the true rank $\hat r=3$ at every contamination proportion.

\begin{table*}[!ht]
\centering
\scriptsize
\caption{Frobenius estimation error $\|\bs\Delta\|_F$ of all methods across different contamination proportions under Normal and Cauchy noise. Entries are mean (SE) over 100 replications; bold marks the best non-oracle result.}
\begin{tabular}{llcccccc}
\toprule
Noise & $O/N$ & Full-sample & D4R & DC-D4R & Dist-CSL & Dist-QRR & Dist-RRR \\
\midrule
Normal & 0.05 & 0.230(0.002) & \textbf{0.233}(0.002) & 0.369(0.010) & 1.698(0.041) & 2.174(0.141) & 3.661(0.040) \\
       & 0.10 & 0.238(0.002) & \textbf{0.240}(0.002) & 0.394(0.011) & 3.283(0.244) & 2.342(0.131) & 5.411(0.143) \\
       & 0.15 & 0.246(0.002) & \textbf{0.249}(0.002) & 0.405(0.011) & 4.261(0.269) & 2.488(0.174) & 6.345(0.106) \\
       & 0.20 & 0.254(0.002) & \textbf{0.260}(0.002) & 0.436(0.014) & 5.634(0.840) & 2.629(0.140) & 7.447(0.311) \\
\midrule
Cauchy & 0.05 & 0.744(0.006) & \textbf{1.489}(0.011) & 3.222(0.012) & 8.553(4.846) & 2.742(0.178) & 7.255(0.523) \\
       & 0.10 & 0.768(0.006) & \textbf{1.552}(0.014) & 2.482(0.089) & 3.953(0.203) & 2.779(0.128) & 8.002(0.199) \\
       & 0.15 & 0.784(0.006) & \textbf{1.604}(0.015) & 2.171(0.052) & 4.360(0.249) & 2.805(0.191) & 8.625(0.204) \\
       & 0.20 & 0.810(0.007) & \textbf{1.661}(0.015) & 2.186(0.052) & 5.342(0.845) & 3.149(0.170) & 9.526(0.400) \\
\bottomrule
\end{tabular}
\label{tab:sim42_l2}
\end{table*}

\subsection{Effect of signal strength}\label{app:signal}
\begin{figure*}[t]
\centering
\includegraphics[width=0.7\linewidth]{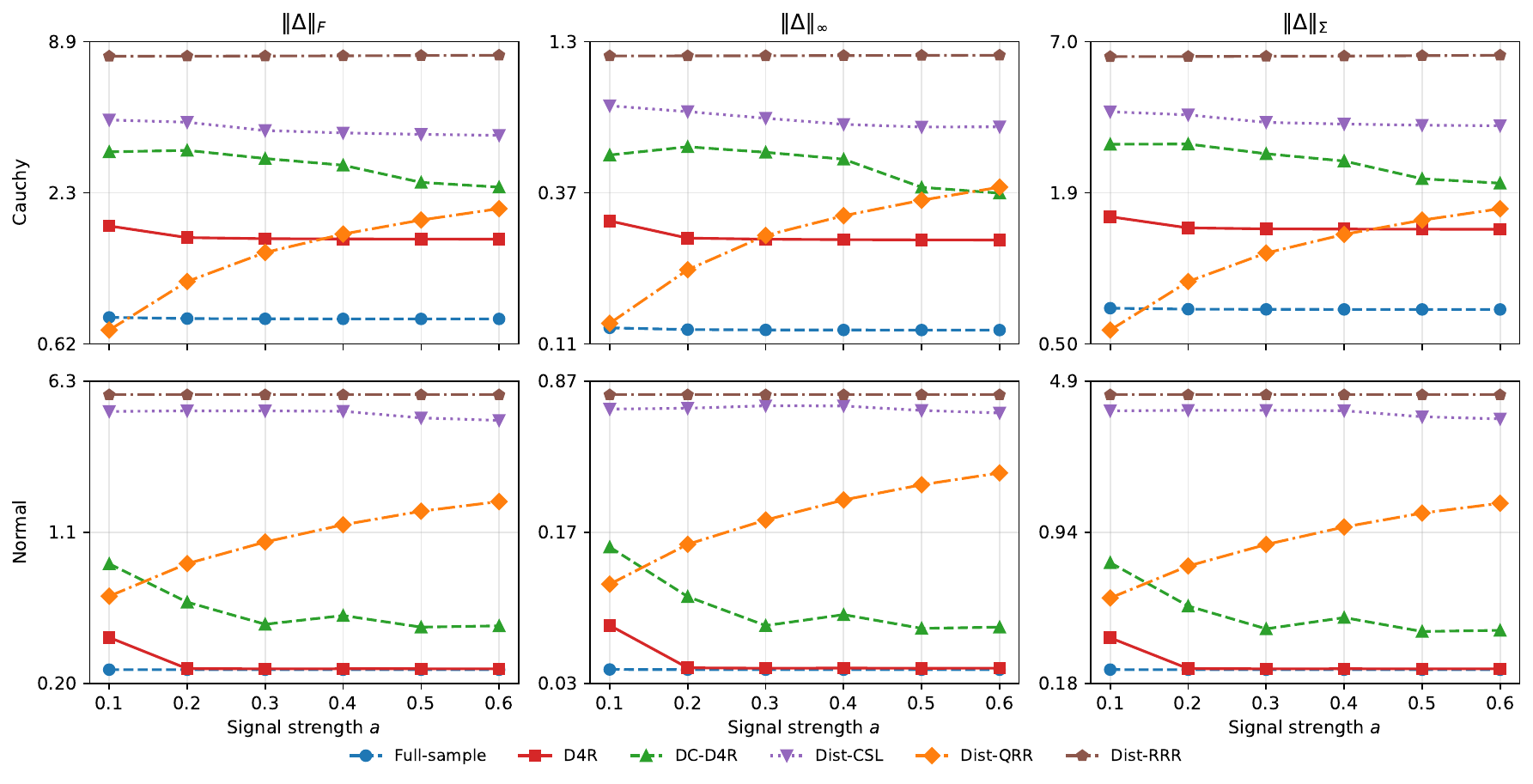}\\[6pt]
\includegraphics[width=0.7\linewidth]{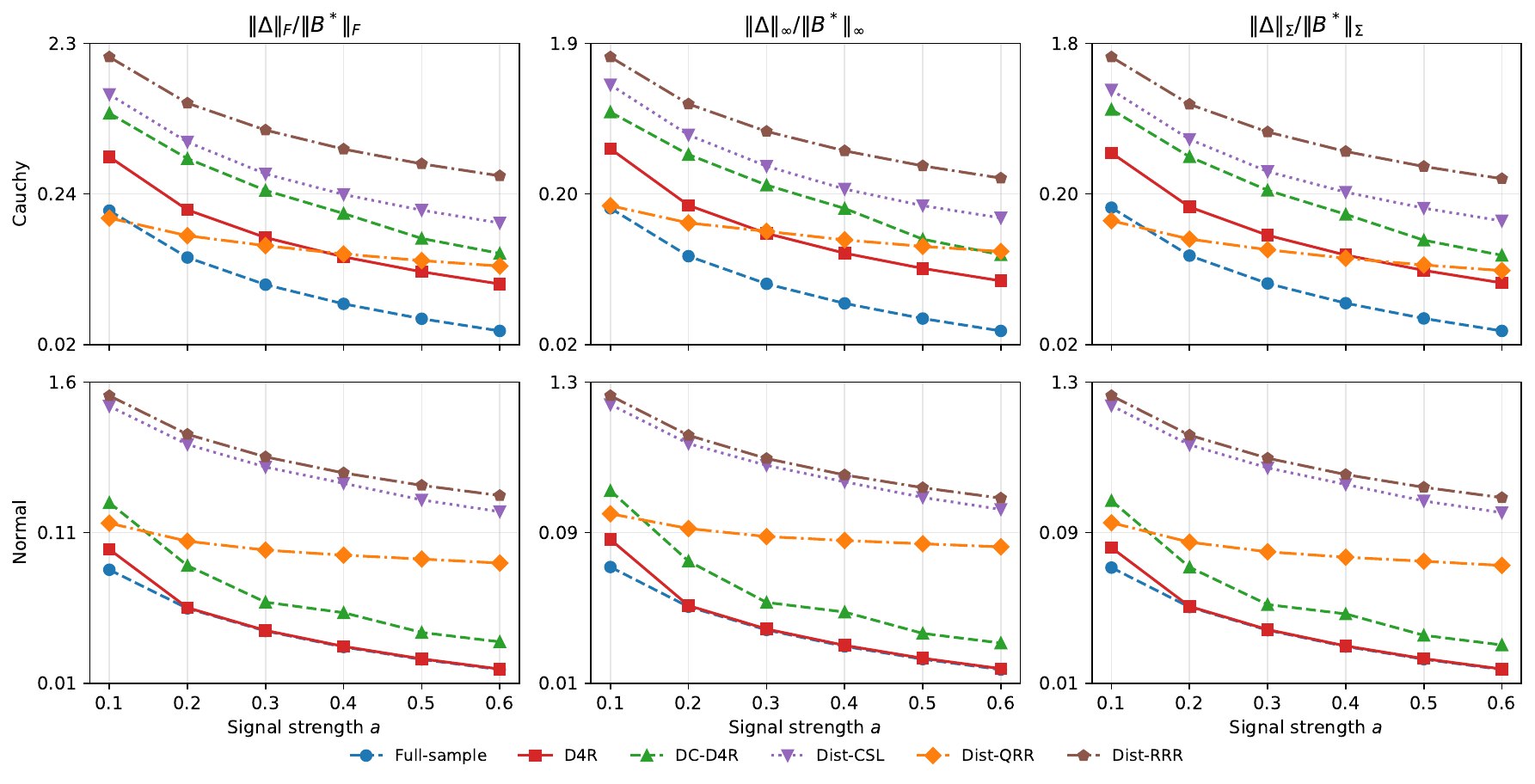}
\caption{Absolute and relative estimation errors of all methods across different signal strengths $a$ under Normal and Cauchy noise. The upper panels report $\|\bs \Delta\|_F$, $\|\bs \Delta\|_\infty$ and $\|\bs \Delta\|_\Sigma$, whereas the bottom panels report their corresponding relative errors.}
\label{fig:sim_signal}
\end{figure*}

Figure~\ref{fig:sim_signal} reports the absolute (top) and relative (bottom) estimation errors as the signal strength $a$ increases from $0.1$ to $0.6$, under both Normal and Cauchy noise. D4R remains close to the Full-sample oracle across the entire signal range in both absolute and relative terms. Dist-QRR exhibits nearly constant or slightly decreasing relative error, but its absolute error increases with $a$ across all three metrics. Dist-CSL and Dist-RRR remain substantially less accurate throughout.

\subsection{Statistical significance}\label{app:stat_sign}
To assess whether D4R's improvements are statistically significant, we apply the two-sided Wilcoxon signed-rank test to the paired per-replication errors of D4R versus each competitor (100 paired observations per cell). Tables~\ref{tab:wilcoxon_noise} and~\ref{tab:wilcoxon_machines} report the p-values. All improvements are significant at the $p<0.001$ level except a single cell (D4R v.s. DC-D4R under Cauchy noise at $m=100$, $p=0.196$), where the two methods converge to comparable accuracy as the total sample size grows large.

\begin{table}[!ht]
\centering
\caption{Wilcoxon signed-rank test $p$-values comparing D4R with each competing method under four noise distributions, based on $\|\bs\Delta\|_F$ over 100 paired replications.}
\begin{tabular}{lcccc}
\toprule
Noise & DC-D4R & Dist-CSL & Dist-QRR & Dist-RRR \\
\midrule
Normal  & $<10^{-17}$ & $<10^{-17}$ & $<10^{-17}$ & $<10^{-17}$ \\
Laplace & $<10^{-17}$ & $<10^{-17}$ & $<10^{-17}$ & $<10^{-17}$ \\
$t_3$   & $<10^{-17}$ & $<10^{-17}$ & $<10^{-17}$ & $<10^{-17}$ \\
Cauchy  & $<10^{-17}$ & $<10^{-17}$ & $<10^{-14}$ & $<10^{-17}$ \\
\bottomrule
\end{tabular}
\label{tab:wilcoxon_noise}
\end{table}

\begin{table}[!ht]
\centering
\caption{Wilcoxon signed-rank test $p$-values comparing D4R with each competing method across different numbers of machines under Normal and Cauchy noise, based on $\|\bs\Delta\|_F$ over 100 paired replications.}
\begin{tabular}{llcccc}
\toprule
Noise & $m$ & DC-D4R & Dist-CSL & Dist-QRR & Dist-RRR \\
\midrule
Normal & 10  & $<10^{-17}$ & $<10^{-17}$ & $<10^{-17}$ & $<10^{-17}$ \\
       & 15  & $<10^{-17}$ & $<10^{-17}$ & $<10^{-17}$ & $<10^{-17}$ \\
       & 20  & $<10^{-17}$ & $<10^{-17}$ & $<10^{-17}$ & $<10^{-17}$ \\
       & 35  & $<10^{-15}$ & $<10^{-17}$ & $<10^{-17}$ & $<10^{-17}$ \\
       & 50  & $<10^{-11}$ & $<10^{-17}$ & $<10^{-17}$ & $<10^{-17}$ \\
       & 75  & $<10^{-15}$ & $<10^{-17}$ & $<10^{-17}$ & $<10^{-17}$ \\
       & 100 & $<10^{-15}$ & $<10^{-17}$ & $<10^{-17}$ & $<10^{-17}$ \\
\midrule
Cauchy & 10  & $<10^{-17}$ & $<10^{-17}$ & $<10^{-15}$ & $<10^{-17}$ \\
       & 15  & $<10^{-17}$ & $<10^{-17}$ & $<10^{-15}$ & $<10^{-17}$ \\
       & 20  & $<10^{-17}$ & $<10^{-17}$ & $<10^{-14}$ & $<10^{-17}$ \\
       & 35  & $<10^{-13}$ & $<10^{-17}$ & $<10^{-12}$ & $<10^{-17}$ \\
       & 50  & $<10^{-8}$  & $<10^{-17}$ & $<10^{-17}$ & $<10^{-17}$ \\
       & 75  & $<10^{-4}$  & $<10^{-17}$ & $<10^{-17}$ & $<10^{-17}$ \\
       & 100 & 0.196 & $<10^{-17}$ & $<10^{-17}$ & $<10^{-17}$ \\
\bottomrule
\end{tabular}
\label{tab:wilcoxon_machines}
\end{table}

\subsection{Computational time comparison}\label{app:time}
Table~\ref{tab:runtime_appendix} reports computation times under Normal and Cauchy noise for different numbers of machines.

\begin{table*}[!ht]
\centering
\scriptsize
\setlength{\tabcolsep}{4pt}
\caption{Computational time (in seconds) of all methods across different numbers of machines under Normal and Cauchy noise.}
\begin{tabular}{l cccc cccc}
\toprule
& \multicolumn{4}{c}{Normal} & \multicolumn{4}{c}{Cauchy} \\
\cmidrule(lr){2-5}\cmidrule(lr){6-9}
Method & $m=10$ & $m=20$ & $m=50$ & $m=100$ & $m=10$ & $m=20$ & $m=50$ & $m=100$ \\
\midrule
Full-sample & 0.027(0.003) & 0.052(0.003) & 0.206(0.004) & 0.739(0.005) & 0.116(0.003) & 0.268(0.003) & 1.284(0.009) & 6.050(0.053) \\
D4R         & 0.560(0.015) & 0.844(0.027) & 1.751(0.065) & 3.229(0.123) & 0.527(0.005) & 0.700(0.014) & 1.358(0.041) & 2.358(0.070) \\
DC-D4R      & 0.937(0.022) & 2.024(0.047) & 5.341(0.120) & 11.060(0.253) & 0.649(0.079) & 1.176(0.147) & 2.448(0.299) & 4.388(0.529) \\
Dist-CSL    & 1.166(0.036) & 3.078(0.059) & 7.397(0.238) & 15.694(0.507) & 3.460(0.034) & 6.361(0.038) & 11.440(0.077) & 20.034(0.109) \\
Dist-QRR    & 0.834(0.008) & 1.094(0.033) & 1.285(0.017) & 2.044(0.016) & 1.147(0.014) & 1.125(0.014) & 1.398(0.019) & 2.300(0.039) \\
Dist-RRR    & 0.161(0.015) & 0.228(0.016) & 0.254(0.009) & 0.618(0.034) & 0.175(0.013) & 0.201(0.012) & 0.321(0.012) & 3.369(0.524) \\
\bottomrule
\end{tabular}
\label{tab:runtime_appendix}
\end{table*}

\subsection{Additional real-data results}\label{app:real_data}
Table~\ref{tab:real_appendix} reports the test MSE of all competing methods on Facebook Live and Facebook Metrics across different contamination proportions. Among distributed methods, D4R achieves the lowest or tied-lowest test MSE at every contamination level and remains stable as $O/N$ increases. Compared with Centralized 4R, D4R achieves lower test MSE on Facebook Live but higher test MSE on Facebook Metrics.

\begin{table*}[!ht]
\centering
\scriptsize
\caption{Test MSE of all competing methods on Facebook Live and Facebook Metrics across different contamination proportions. Entries are mean (SE) over 100 train/test splits; bold marks the best result among distributed methods.}
\begin{tabular}{llcccccc}
\toprule
Dataset & $O/N$ & D4R & DC-D4R & Dist-CSL & Dist-QRR & Dist-RRR & Centralized 4R \\
\midrule
Facebook Live
 & 0.05 & \textbf{0.836}(0.003) & \textbf{0.836}(0.003) & 0.839(0.005) & 0.867(0.003) & 1.171(0.019) & 0.844(0.013) \\
($N_{\mathrm{total}}=7050$
 & 0.10 & \textbf{0.836}(0.003) & \textbf{0.836}(0.003) & 1.526(0.032) & 0.868(0.003) & 1.496(0.033) & 0.846(0.013) \\
$p=7,\ q=8$
 & 0.15 & \textbf{0.835}(0.003) & \textbf{0.835}(0.003) & 1.831(0.055) & 0.868(0.003) & 1.737(0.048) & 0.848(0.014) \\
$m=5$)
 & 0.20 & \textbf{0.836}(0.003) & \textbf{0.836}(0.003) & 2.466(0.120) & 0.875(0.004) & 2.154(0.078) & 0.851(0.014) \\
\midrule
Facebook Metrics
 & 0.05 & \textbf{0.839}(0.011) & 0.849(0.009) & 0.884(0.048) & 0.860(0.009) & 1.309(0.048) & 0.806(0.028) \\
($N_{\mathrm{total}}=495$
 & 0.10 & \textbf{0.837}(0.010) & 0.854(0.011) & 0.851(0.016) & 0.861(0.009) & 1.912(0.114) & 0.808(0.027) \\
$p=9,\ q=12$
 & 0.15 & \textbf{0.834}(0.009) & 0.856(0.010) & 0.880(0.041) & 0.865(0.009) & 2.174(0.119) & 0.811(0.026) \\
$m=3$)
 & 0.20 & \textbf{0.839}(0.009) & 0.866(0.011) & 0.846(0.011) & 0.866(0.009) & 2.546(0.120) & 0.799(0.020) \\
\bottomrule
\end{tabular}
\label{tab:real_appendix}
\end{table*}

\subsection{Robustness to shifted covariates}
\label{app:covariate_shift}

We further evaluate D4R under simultaneous covariate shifts and response contamination.
Specifically, 10\% of the design rows are shifted in a common direction by a vector
whose norm equals the median norm of the clean design rows. A separately selected
10\% of the response rows receive Gaussian contamination with standard deviation
0.5, consistent with Section~\ref{sec:exp:sim}. Responses are generated using the
shifted design. Table~\ref{tab:covariate_shift} reports the estimation results.
D4R achieves a Frobenius error of 0.233, comparable to the full-sample oracle
(0.232), and outperforms the other distributed methods.

\begin{table*}[!htbp]
\centering
\small
\caption{Coefficient estimation errors and selected ranks under shifted
covariates and response contamination. Entries are mean (SE) over
100 replications; bold marks the best non-oracle result.}
\label{tab:covariate_shift}
\begin{tabular}{lcccc}
\toprule
Method & $\|\bs\Delta\|_F$ & $\|\bs\Delta\|_\infty$
       & $\|\bs\Delta\|_\Sigma$ & $\hat r$ \\
\midrule
Full-sample & 0.232(0.004) & 0.039(0.002) & 0.204(0.004) & 3.0(0.0) \\
D4R         & \textbf{0.233}(0.005) & \textbf{0.040}(0.002)
            & \textbf{0.205}(0.004) & \textbf{3.0}(0.0) \\
DC-D4R      & 0.256(0.009) & 0.044(0.003) & 0.226(0.008) & 3.0(0.0) \\
Dist-CSL    & 2.842(0.271) & 0.477(0.046) & 2.411(0.203) & 3.9(0.4) \\
Dist-QRR    & 2.554(0.471) & 0.527(0.087) & 2.083(0.349) & 3.2(0.2) \\
Dist-RRR    & 4.876(0.064) & 0.676(0.024) & 3.868(0.043) & 15.0(0.0) \\
\bottomrule
\end{tabular}
\end{table*}

\subsection{Simulations with larger feature dimensions}
\label{app:larger_dimensions}

We additionally consider feature dimensions
$p\in\{30,40,50\}$, with corresponding local sample sizes
$n\in\{400,500,600\}$, while keeping all other settings unchanged.
Table~\ref{tab:larger_dimensions} reports the estimation
errors and selected ranks. D4R achieves Frobenius errors
close to those of the full-sample oracle and consistently
selects rank 3.

\begin{table*}[t]
\centering
\caption{Coefficient estimation errors and selected ranks for increasing feature dimensions and local sample sizes. Entries are mean (SE) over 100 replications.}
\label{tab:larger_dimensions}
\begin{tabular}{cclcccc}
\toprule
$p$ & $n$ & Method &
$\|\bs\Delta\|_F$ &
$\|\bs\Delta\|_\infty$ &
$\|\bs\Delta\|_\Sigma$ &
$\hat r$ \\
\midrule
30 & 400 & Full-sample & 0.194 (0.003) & 0.024 (0.001) & 0.169 (0.003) & 3.0 (0.0) \\
   &     & D4R         & 0.202 (0.003) & 0.025 (0.001) & 0.176 (0.002) & 3.0 (0.0) \\
   &     & DC-D4R      & 0.217 (0.007) & 0.029 (0.002) & 0.187 (0.006) & 3.0 (0.0) \\
   &     & Dist-CSL    & 3.810 (0.285) & 0.464 (0.031) & 3.170 (0.213) & 4.5 (0.5) \\
   &     & Dist-QRR    & 3.544 (0.391) & 0.521 (0.082) & 2.777 (0.307) & 3.0 (0.0) \\
   &     & Dist-RRR    & 7.232 (0.140) & 0.746 (0.027) & 5.653 (0.105) & 30.0 (0.0) \\
\midrule
40 & 500 & Full-sample & 0.189 (0.001) & 0.021 (0.001) & 0.163 (0.002) & 3.0 (0.0) \\
   &     & D4R         & 0.197 (0.002) & 0.022 (0.001) & 0.167 (0.002) & 3.0 (0.0) \\
   &     & DC-D4R      & 0.203 (0.004) & 0.021 (0.001) & 0.174 (0.004) & 3.0 (0.0) \\
   &     & Dist-CSL    & 4.040 (0.425) & 0.468 (0.055) & 3.278 (0.292) & 4.5 (0.6) \\
   &     & Dist-QRR    & 6.966 (0.373) & 0.908 (0.054) & 5.629 (0.295) & 3.0 (0.0) \\
   &     & Dist-RRR    & 8.287 (0.054) & 0.760 (0.023) & 6.440 (0.037) & 37.6 (0.3) \\
\midrule
50 & 600 & Full-sample & 0.183 (0.003) & 0.017 (0.001) & 0.154 (0.002) & 3.0 (0.0) \\
   &     & D4R         & 0.194 (0.004) & 0.019 (0.001) & 0.161 (0.002) & 3.0 (0.0) \\
   &     & DC-D4R      & 0.194 (0.004) & 0.020 (0.001) & 0.163 (0.003) & 3.0 (0.0) \\
   &     & Dist-CSL    & 4.775 (0.439) & 0.501 (0.057) & 3.834 (0.315) & 4.9 (0.6) \\
   &     & Dist-QRR    & 8.837 (0.350) & 1.019 (0.090) & 6.814 (0.279) & 3.0 (0.0) \\
   &     & Dist-RRR    & 9.737 (0.191) & 0.844 (0.058) & 7.558 (0.146) & 40.0 (0.0) \\
\bottomrule
\end{tabular}
\end{table*}

\begingroup

\subsection{Comparison at matched communication volumes}
\label{app:matched_communication}

We compare D4R and Dist-CSL under the simulation settings
of Figure~\ref{fig:sim_rounds}. Both methods follow the
same $p\times q$ message-exchange schedule, transmitting
$2(m-1)pq$ floating-point values per round through
coefficient broadcasts and gradient uploads.
Table~\ref{tab:matched_communication} reports their
Frobenius and $\Sigma$-norm estimation errors at selected
rounds, together with the corresponding communication costs.

\begin{table*}[t]
\centering
\footnotesize
\setlength{\tabcolsep}{2pt}
\renewcommand{\arraystretch}{1.15}

\caption{Comparison of D4R and Dist-CSL at matched
communication volumes under the settings of
Figure~\ref{fig:sim_rounds}. Estimation errors are
reported as mean (SE) over 100 replications.
Communication costs cover a single model fit and
exclude rank-selection overhead.}
\label{tab:matched_communication}

\begin{tabular}{llrrccc}
\toprule
& &
\multicolumn{2}{c}{Communication (floats)} &
\multicolumn{3}{c}{Estimation error} \\
\cmidrule(lr){3-4}
\cmidrule(lr){5-7}
$(n,m)$ & Method
& Per round (up + down) & Total ($u=8$)
& $u=1$ & $u=5$ & $u=8$ \\
\midrule

\multicolumn{7}{l}{
\textit{Panel A: Frobenius error
$\|\Delta\|_F$}
} \\
\addlinespace[3pt]

$(500,8)$ & D4R
& 8,400 (4,200 + 4,200) & 67,200
& 8.553 (0.547)
& {0.246 (0.005)}
& {0.239 (0.005)} \\
& Dist-CSL
& 8,400 (4,200 + 4,200) & 67,200
& 9.003 (0.665)
& 2.497 (0.078)
& 2.277 (0.057) \\

\addlinespace[3pt]

$(800,5)$ & D4R
& 4,800 (2,400 + 2,400) & 38,400
& 6.973 (0.195)
& {0.240 (0.004)}
& {0.239 (0.005)} \\
& Dist-CSL
& 4,800 (2,400 + 2,400) & 38,400
& 7.099 (0.335)
& 2.284 (0.051)
& 2.265 (0.051) \\

\addlinespace[3pt]

$(1000,4)$ & D4R
& 3,600 (1,800 + 1,800) & 28,800
& 6.301 (0.255)
& {0.241 (0.004)}
& {0.239 (0.005)} \\
& Dist-CSL
& 3,600 (1,800 + 1,800) & 28,800
& 6.133 (0.294)
& 2.238 (0.055)
& 2.221 (0.056) \\

\midrule
\multicolumn{7}{l}{
\textit{Panel B: $\Sigma$-norm error
$\|\Delta\|_\Sigma$}
} \\
\addlinespace[3pt]

$(500,8)$ & D4R
& 8,400 (4,200 + 4,200) & 67,200
& 7.106 (0.421)
& {0.215 (0.004)}
& {0.210 (0.004)} \\
& Dist-CSL
& 8,400 (4,200 + 4,200) & 67,200
& 7.270 (0.426)
& 2.240 (0.064)
& 1.993 (0.032) \\

\addlinespace[3pt]

$(800,5)$ & D4R
& 4,800 (2,400 + 2,400) & 38,400
& 6.044 (0.271)
& {0.211 (0.004)}
& {0.210 (0.004)} \\
& Dist-CSL
& 4,800 (2,400 + 2,400) & 38,400
& 5.636 (0.252)
& 2.000 (0.028)
& 1.981 (0.028) \\

\addlinespace[3pt]

$(1000,4)$ & D4R
& 3,600 (1,800 + 1,800) & 28,800
& 5.575 (0.361)
& {0.211 (0.004)}
& {0.210 (0.004)} \\
& Dist-CSL
& 3,600 (1,800 + 1,800) & 28,800
& 4.916 (0.242)
& 1.954 (0.032)
& 1.935 (0.034) \\

\bottomrule
\end{tabular}
\end{table*}

Table~\ref{tab:matched_communication} shows that D4R
achieves substantially lower Frobenius and $\Sigma$-norm
estimation errors than Dist-CSL across all three
configurations by round 5, at matched communication volumes.

For the complete D4R procedure, fitting eight candidate
ranks over $T$ rounds requires $16(m-1)Tpq$ transmitted
values. RSC evaluation incurs at most
$8(m-1)(pq+1)$ additional values through coefficient
broadcasts and residual-sum-of-squares uploads.
Thus, the total communication volume is at most
$16(m-1)Tpq+8(m-1)(pq+1)$ floating-point values,
with no additional communication required for local
hBIC selection.

\endgroup

\section{Computing environment}\label{app:environment}
All experiments were conducted on a personal computer running macOS 15.7 (64-bit, Apple silicon), equipped with an Apple M2 Pro chip (10-core CPU) and 16~GB of memory. All computations were performed on the CPU. The implementation was developed in Python 3.9 using NumPy ($\geq1.26$), SciPy ($\geq1.13$), and Matplotlib ($\geq3.9$).

\end{document}